\documentclass[10pt,twocolumn,twoside]{IEEEtran}

\usepackage{hyperref,color} 
\usepackage[noadjust]{cite}
\usepackage{bm}
\usepackage{amsfonts, amsmath, amssymb, bbm}
\usepackage[framemethod=tikz]{mdframed}
\usepackage{graphicx}\usepackage{pgfplots,float,makecell}\usetikzlibrary{arrows}
\usepackage{tikz}\usepackage{textcomp}\usepackage{enumerate}
\usetikzlibrary{shapes.geometric}
\usepackage[textwidth=30mm]{todonotes}
\usetikzlibrary{positioning}
\usepackage{subfigure}
\usepackage{algpseudocode}
\usepackage{algorithmicx}

\newtheorem{theorem}{Theorem}
\newtheorem{corollary}{Corollary}
\newtheorem{lemma}{Lemma}
\newtheorem{assumption}{Assumption}
\newtheorem{proposition}{Proposition}
\newtheorem{example}{Example}
\newtheorem{remark}{Remark}

\def\qed{\hfill \vrule height 7pt width 7pt depth 0pt\medskip}
\newcommand{\ds}{\displaystyle}
\newcommand{\mbb}{\mathbb}
\newcommand{\ba}{\begin{array}}
\newcommand{\ea}{\end{array}}

\newcommand{\mb}{\boldsymbol}
\newcommand{\1}{\mathbbm{1}}
\renewcommand{\l}{\left}\renewcommand{\r}{\right}
\newcommand{\be}{\begin{equation}}
\newcommand{\ee}{\end{equation}}

\newcommand{\ups}{\upsilon}

\newcommand{\mc}{\mathcal}

\newcommand{\E}{\mathbb{E}}

\newcommand{\R}{\mathbb{R}}

\newcommand{\de}{\mathrm{d}}

\DeclareMathOperator{\tr}{tr}

\def\E{\mathbb{E}}
\def\R{\mathbb{R}}

\def\trace{{\rm tr}\,}

\begin{document}
 \title{Targeting Interventions for Volatility Reduction in Network Systems---Part II: Correlated Shocks}
\author{Leonardo Cianfanelli, Luca Damonte, Giacomo Como, and Fabio Fagnani\thanks{Some of the results in the paper appeared in preliminary form in \cite{cianfanelli2026cdc}.}
\thanks{
	L.~Cianfanelli and G.~Como are with the Department of Mathematical Sciences ``G.L. Lagrange,'' Politecnico di Torino, 10129 Torino, Italy (e-mail: {leonardo.cianfanelli; giacomo.como}@polito.it). G.~Como is also with the Department of Automatic Control, Lund University, 22100 Lund, Sweden. 
	L.~Damonte is with Liceo Scientifico “Michelangelo”, Cagliari, Italy (e-mail: lucadamo1993@gmail.com). F.~Fagnani was with the Department of Mathematical Sciences ``G.L. Lagrange,'' Politecnico di Torino, 10129 Torino, Italy. He passed away in 2026.}
} 

\maketitle
\thispagestyle{empty}

\begin{abstract}
	We study intervention design problems for optimal volatility reduction in linear network equilibrium models driven by correlated exogenous shocks. A planner attenuates the shocks at the nodes under a quadratic budget constraint, in order to minimize a quadratic measure of the equilibrium fluctuations, either for a known shock covariance matrix or against an adversary that selects the covariance matrix after observing the intervention. On a star network, we show analytically that interventions designed for idiosyncratic shocks can be arbitrarily worse than optimal when the adversary is allowed to correlate the shocks. For both problems, under suitable positivity assumptions, we prove that the optimal intervention is unique, continuous, and non-decreasing in the available budget, and that the set of nodes receiving a nontrivial intervention grows through a finite sequence of budget thresholds. Above the largest threshold, the intervention is proportional to a network centrality that we characterize explicitly. Below it, we obtain a closed-form parametrization of the solution in the robust problem and a differential characterization in the non-robust one, both leading to algorithms that compute the solution for every budget. Finally, we show that, unlike the idiosyncratic case, optimal interventions are no longer of water-filling type.
\end{abstract}
\begin{IEEEkeywords} System volatility, shock propagation, systemic risk, network interventions, volatility reduction.
\end{IEEEkeywords}

\section{Introduction}\label{sec:intro}
Volatility reduction is a relevant problem in several network systems. 
In the first part of our work \cite{PartI}, to which the reader is referred for an extensive introduction and literature review on the subject,  we have studied optimal intervention policies in linear network equilibrium models subject to exogenous idiosyncratic shocks. 
However, shock correlations are unavoidable in many applications, including the opinion-formation and production-network models analyzed in \cite{PartI}; ignoring them may lead to highly suboptimal solutions. For instance, in opinion dynamics, shocks may model the effect of messages coming from media to which agents with similar inclinations will react similarly. In economics, shocks in demand are naturally correlated, for instance across goods that are complementary to one another.

In this paper, we undertake a fundamental analysis of linear network equilibrium models subject to exogenous shocks, possibly exhibiting correlations, and we then design optimal intervention policies to minimize the system volatility, the expected value of a quadratic function of the network equilibrium which may represent different objectives, e.g., the total variance, or the variance of the weighted average. As in \cite{PartI}, we study both a known-covariance problem, in which the shock covariance matrix $K$ is given, as well as a robust problem, in which an adversary selects the shock covariance matrix $K$ after observing the intervention, subject to weighted variance constraints. Unlike in \cite{PartI}, the adversary may choose correlations as well as variances.

Our first contribution is a motivating example on a star network, for which the robust problem can be solved in closed form both when the adversary is restricted to idiosyncratic shocks and when it can correlate them. The example shows that the intervention designed under the assumption of idiosyncratic shocks can be largely suboptimal, by a factor that grows unbounded with the size of the network, when the shocks are in fact correlated.

Our second contribution is a complete characterization of the solutions of both problems. We show that, as in the idiosyncratic case, the optimal intervention is unique, continuous, and non-decreasing in the budget, and that the set of active nodes, i.e., the nodes receiving a non-trivial intervention, grows along a finite sequence of budget thresholds. Above the largest threshold all nodes are active and the optimal intervention is proportional to a vector that plays the role of a centrality measure: in the robust problem, this vector is available in closed form and, in the unweighted case, it reduces to the square root of the degrees in the network with weight matrix $M'QM$, where $M$ is the input-output matrix determining how an input affects the equilibrium value; in the non-robust problem, it is the unique solution of a non-linear system involving the Hadamard product of $K$ and $M'QM$. Below the largest threshold, the two problems behave differently. In the robust case, we obtain the optimal intervention in closed form for every set of active nodes, as a function of a scalar parameter, which yields an algorithm computing exactly the whole curve of optimal interventions in at most $n$ iterations. In the non-robust case, a closed-form solution is not available; nevertheless, we derive a differential equation describing how the solution varies with the Lagrange multiplier of the budget constraint for a fixed set of active nodes, which leads to an algorithm computing the curve of optimal interventions numerically.

Our third contribution concerns the structure of the solutions. With idiosyncratic shocks, a single scalar per node determines both the order in which nodes become active as the budget grows and the size of their intervention, so that the solutions are of water-filling type \cite{PartI}. We show that this property is lost with correlated shocks. The nodes activated first are determined by a different centrality measure than the one governing the high-budget regime: the degree in the network with weight matrix $K\circ M'QM$ for the non-robust problem, and the eigenvector centrality in the network with weight matrix $M'QM$ for the robust one. Moreover, the solution has to be recomputed whenever a node leaves the active set. We illustrate these facts with two minimal examples.

The results also clarify how the two problems relate to their idiosyncratic counterparts. 
The non-robust volatility reduction problem reduces to the formulation in \cite{PartI} when the covariance matrix $K$ is diagonal. Restricting the robust adversary to diagonal covariance matrices likewise recovers the idiosyncratic robust volatility reduction problem. Under the positivity assumptions used here, however, the adversary’s optimal covariance matrix has positive off-diagonal entries; consequently, the optimal intervention generally differs substantially from the one of the robust volatility reduction with idiosyncratic shocks. 


The non-robust problem studied here is a generalization of the one in \cite{PartI}, which is recovered when $K$ is diagonal. In contrast, for the robust problem is not: while restricting the adversary to diagonal $K$ would recover the idiosyncratic robust problem, with the full covariance set, positive correlations are optimal, so the resulting intervention generally differs from the idiosyncratic one.


From a methodological viewpoint, both problems are cast into a common class of convex optimization problems over a compact set, whose structure we analyze through a Lagrangian approach that may be of independent interest. We emphasize that, although for every fixed budget the problems may be solved by standard convex optimization methods, our results characterize the whole family of solutions parametrized by the budget, revealing their structure and allowing for their exact or numerical computation at once.

The analysis requires some assumptions that were not needed in \cite{PartI}. For the non-robust problem, we assume that the matrix $K\circ M'QM$ is positive definite and entrywise non-negative, which holds, for instance, when the interaction matrix is non-negative and irreducible and the shocks are non-negatively correlated. For the robust problem, we assume that $Q$ is completely positive and that the network propagates every component of the $Q$-volatility to every node, a condition satisfied whenever the interaction matrix is non-negative and irreducible, but which may hold also in the presence of some negative interactions.

Some of the results of this paper were presented in preliminary form in \cite{cianfanelli2026cdc}, where the non-robust problem was studied for $Q=I$, and the suboptimality of idiosyncratic designs was shown numerically. With respect to \cite{cianfanelli2026cdc}, this paper considers a general matrix $Q$, introduces and solves the robust problem with correlated shocks, provides the analytical example on the star network and the comparison between the centrality measures, and contains all proofs. 

The rest of the paper is organized as follows. Section~\ref{sec:model} introduces the model, the two optimization problems, and the motivating example. Section~\ref{sec:results} presents the main results and discusses the structure of the optimal interventions through examples. Section \ref{sec:proofs4} contains the proofs, and Section \ref{sec:conclusion} concludes the paper. 

\textbf{Notational conventions:}
For a vector $a$ in $\R^n$, we denote by $[a]$ in $\R^{n\times n}$ the diagonal matrix with diagonal entries $[a]_{ii}=a_i$ for $i=1,2,\ldots,n$, and, given $m$ in $\R$, we denote by $a^{m}$ the vector in $\R^n$ with entries $(a^m)_i = (a_i)^m$. The matrix of all ones and the matrix of all zeros whose row and column indices range over $\mc A$ and $\mc C$ are denoted by $\1_{\mc A \times \mc C}$ and $\mathbf 0_{\mc A \times \mc C}$, respectively. We shall sometimes omit the indices if they may be deduced from the context.
The transpose of a matrix $A$ is denoted by $A'$. The spectral radius of a square matrix $A$ is denoted by $\rho(A)$. A square matrix $A$ is referred to as Schur stable if $\rho(A)<1$. Given a finite set $\mc V = \{1,\dots,n\}$, two subsets $\mc A, \mc B \subseteq \mc V$, and a matrix $M$ in $\R^{\mc V \times \mc V}$, we let $M_{\mc A}$ denote the submatrix consisting of the columns of $M$ with indices in $\mc A$ and $M_{\mc A \times \mc B}$ denote the submatrix consisting of the block of $M$ with row-indices in $\mc A\subseteq\mc V$ and column-indices in $\mc B\subseteq\mc V$. Given a set $\mc A \subseteq \mc V$, its complementary set is denoted $\mc C^{\mc A} = \mc V \setminus \mc A$. The set of symmetric positive semidefinite matrices is denoted as $\mbb{S}^+$. 

\section{Model and problem setting}\label{sec:model}
In this section we introduce the linear network equilibrium and formulate the volatility reduction intervention problems.

\subsection{Linear network equilibrium model}
As in \cite{PartI}, we study the linear network equilibrium
\be\label{system} x=Ax+u+[z]^{-1}w\,,\ee
where the vector $x$ in $\R^n$ collects the equilibrium values of the $n$ nodes, the matrix $A$ in $\R^{n\times n}$ encodes how the nodes affect each other, and $u$ in $\R^n$ is a deterministic input. The random vector $w$ models the exogenous \emph{shocks} hitting the nodes, while the vector $z\ge\1$, referred to as \emph{intervention}, attenuates their effect, so that node $i$ is hit by the shock $w_i/z_i$. Throughout, $A$ is assumed to be Schur stable, which makes $I-A$ invertible and ensures that \eqref{system} admits a unique solution. 
Following \cite{PartI}, we call \(A\) the interaction matrix and $M=(I-A)^{-1}$ the input-output matrix. The network equilibrium then satisfies \be\label{equilibrium-bis} x=(I-A)^{-1}(u+[z]^{-1}w)=M(u+[z]^{-1}w)\,.\ee

We assume that the shocks have zero mean and finite second moments, i.e.,
\be\label{noise-assumptions}\E[w_i]=0\,,\qquad \E[w_i^2]<+\infty\,,\qquad i=1,2,\ldots,n\,.\ee
We denote by
$K=\E[ww']$
their \emph{covariance matrix}. While the first part of this work \cite{PartI} was restricted to \emph{idiosyncratic} shocks, i.e., uncorrelated shocks with variances $K_{ii}=\sigma_i^2\ge0$, no restriction is made here on the correlation structure of $w$.

\subsection{$Q$-volatility}
For a symmetric positive semidefinite matrix $Q$ in $\R^{n\times n}$, the \emph{$Q$-volatility} of the equilibrium \eqref{system} under the intervention $z$ is the weighted measure of its fluctuations
\be\label{system-volatility}\Phi_Q(z)=\E\left[(x-\E[x])'Q(x-\E[x])\right]\,.\ee
To rule out trivial cases, we assume that $Q \neq \mb 0$.

Under an intervention  $z$, the covariance of the attenuated shock $[z]^{-1}w$ becomes $[z]^{-1}K[z]^{-1}$. Hence, it follows from \cite[Proposition 1]{PartI} that the $Q$-volatility can be characterized as 
\be\label{PhiQ-intervention-general}\Phi_Q(z)=
\tr(W[z]^{-1}K[z]^{-1}) = 
(z^{-1})'\Omega z^{-1}\,,
\ee
where the symmetric matrix $\Omega$ in $\R^{n \times n}$ is defined as the Hadamard product between $K$ and the matrix $W:=M'QM$, that is,
\be\label{eq:Omega}
\Omega_{ij} = K_{ij} W_{ij}\, \quad \forall i,j = 1,\dots,n.
\ee
Note that, due to the symmetry of $K$, it holds $$\Phi_Q(\1) = \tr(WK) = \sum_{i,j} K_{ij} W_{ij}\,.$$ 

\subsection{Optimal volatility reduction}
In this section, we consider a planner who can attenuate the shocks hitting the nodes and aims to minimize the $Q$-volatility \eqref{system-volatility}. 
Setting $z_i\ge1$ attenuates node $i$’s shock by the factor $1/z_i$ and incurs a cost $\alpha_i^2z_i^2$, 
where the weight $\alpha_i>0$ is given. The total intervention cost cannot exceed the available budget $\beta$, i.e.,
\be\label{budget-constraint} \sum_{i=1}^{n}\alpha_i^2z_i^{2}\le\beta\,.\ee
Since $z\ge\1$, this constraint can be satisfied if and only if
$\beta\ge\beta_{\min}:=\sum_{i=1}^{n}\alpha_i^2$,
which we assume from now on. The set of admissible interventions is then
\be\label{Zbeta}\mathcal Z_{\beta}=\{z\in\mathbb R^n_+\;|\; z \ge \1,\; \sum_{i=1}^{n}\alpha_i^2z_i^{2}\le\beta\}\,,\ee
and the \emph{optimal volatility reduction problem} reads
\be\label{prob:min}\min_{\ds z\in\mathcal Z_{\beta}}\Phi_Q(z)\,.\ee

\subsection{Robust volatility reduction}\label{sec:min-max}
In many applications, the covariance of the shocks is not known to the planner. We therefore also study a worst-case version of the problem, in which $K$ is selected by an adversary among the covariance matrices whose weighted variances satisfy $\sum_{i=1}^{n}\eta_i^2K_{ii}\le 1$
for given positive weights $\eta_i$, $i=1,2,\ldots,n$. Denoting the set of such matrices by
\be\label{eq:S_eta}\mbb{S}^+_{\eta}=\big\{\ds K\in \mbb{S}^+\,|\, \sum_{i=1}^{n}\eta_i^2K_{ii}\le 1\big\}\,,\ee
the planner solves the min-max problem
\be\label{prob:min-max}\min_{\substack{\ds z\in\mathcal Z_{\beta}}} \max_{\substack{\ds K\in\mbb{S}^+_{\eta}}}\Phi_Q(z,\ds K)\,,\ee
where $\Phi_Q(z,\ds K)$ is the $Q$-volatility \eqref{system-volatility} obtained with intervention $z$ and covariance matrix $K$. The dependence on $K$ is made explicit here to stress that the covariance matrix is a decision of the adversary rather than fixed in advance. The order of the two optimizations reflects the timing of the interaction: the planner commits to $z$ first, and the adversary, after observing $z$, selects the most harmful covariance matrix. Defining the worst-case $Q$-volatility
\be\label{eq:Psi}\bar\Phi_Q(z) = \max_{\substack{\ds K\in\mbb{S}^+_{\eta}}}\Phi_Q(z, \ds K)\,,\ee
problem \eqref{prob:min-max} can be equivalently written as
\be\label{prob:min-robust}\min_{\substack{\ds z\in\mathcal Z_{\beta}}} \bar\Phi_Q(z)\,.\ee

\subsection{A motivating example}

Before presenting our results, we show on a simple network that neglecting correlations can be very costly: an intervention designed for idiosyncratic shocks may perform poorly when the shocks are in fact correlated.

\begin{example}\label{ex:star}
	Consider a star network with interaction matrix 
	as in \cite[eq. (22)]{PartI}, with $\ups = \tau\in(0,1)$.
	Node $1$ is the hub of the star, while each of the other $n-1$ nodes, which we call spokes, interacts with the hub only. Assume that $\alpha_i=1$ and $\eta_i=1$, for $i=1,2,\dots,n$.
	We now compute the solution of the robust volatility reduction problem \eqref{prob:min-max} with $Q=I$ and the $Q$-volatility under the optimal robust intervention. A similar analysis was performed in \cite{cianfanelli2026cdc} for the non-robust case.
	
	We first consider the case where $K$ is constrained to be diagonal, i.e., the adversary is not allowed to correlate the nodes' shocks, which was analyzed in \cite{PartI}.
	In this case, for low budget $\beta$ the hub is the only node to target, followed, when $\beta$ is large enough, by all spokes.
	As shown in \cite{PartI}, the transition where all nodes become protected occurs at $$\beta_{id}^0=n-1+\pi_1^2/\pi_{\ell}^2\,,$$
	where $\pi_i$
	represents the \emph{$Q$-target centrality} of node $i$, defined as the square root of the $i$-th diagonal element of matrix $W = M'QM$ and computed in \cite{PartI}.
	Let $z^{id}(\beta)$ denote the optimal robust protection vector as a function of the budget $\beta$ for the case of idiosyncratic shocks. The optimal $Q$-volatility is
	$$\bar\Phi_Q^{id}(z^{id}(\beta))=\l\{\ba{@{}ll} \frac{\pi_1^2}{\beta-n+1} & \mbox{ if } \beta<\beta_{id}^0\\[7pt] \frac{\pi_1^2+(n-1)\pi_{\ell}^2}{\beta} & \mbox{ if } \beta\ge\beta_{id}^0\,.\ea\r.$$
	
	We now consider the robust volatility reduction problem in case of correlated shocks \eqref{prob:min-max} and let $z^{sp}(\beta)$ denote its solution (the explicit characterization of the solutions of such problem will be provided in the next section).
	Also in this case the hub is the first node to target, followed by all spokes when the budget is sufficiently large, as in the idiosyncratic case.
	The transition occurs at
	$$\beta_{sp}^0=n-1+\l(\frac{\hat h_{\tau}^n\pi_1}{\hat s_{\tau}^n\pi_{\ell}}\r)^2\,,$$
	where $\theta = 1-\tau^2$ and
	$$
	\begin{aligned}\hat h_{\tau}^n &= \sqrt{1+\frac{n\tau}{(n-1)\tau^2+1}}\\[5pt]
		\hat s_{\tau}^n &=\sqrt{\frac{(n-1)(1+\tau)(1+\frac{\tau}{n-1})}{1+\frac{\tau^2}{n-1}+(n-2)\theta^2}}\,.\end{aligned}$$
	The resulting optimal $Q$-volatility is
	$$\bar\Phi_Q^{sp}(z^{sp}(\beta))=\l\{\ba{@{}ll} \rho\l(MM'-\frac{\beta-n}{\beta-n+1}M_1M_1'\r) & \mbox{ if } \beta<\beta_{sp}^0\\[7pt] \frac{(\hat h_{\tau}^n \pi_1)^2+(n-1)(\hat s_{\tau}^n \pi_{\ell})^2}{\beta} & \mbox{ if } \beta\ge\beta_{sp}^0\,.\ea\r.$$
	First notice that $\beta_{sp}^0\le\beta_{id}^0$ if and only if $\hat h_{\tau}^n\le \hat s_{\tau}^n$.
	Consider now the index $$\delta(\beta)=\frac{\bar\Phi_Q^{sp}(z^{id}(\beta))}{\bar\Phi_Q^{sp}(z^{sp}(\beta))}\,,$$ 
	i.e., the factor by which the worst-case $Q$-volatility increases if the planner adopts $z^{id}$ instead of $z^{sp}$ in the presence of correlated shocks. We now want to study the behavior of $\delta$ when $\tau$ grows to one or $n$ grows to infinity.
	Consider the case $\beta_{sp}^0\le \beta_{id}^0$, which occurs if $\tau$ is sufficiently close to $1$ and $n$ is sufficiently large.
	Then, setting $r=\pi_{\ell}/\pi_1$, we obtain
	$$\delta(\beta)=\l\{\ba{@{}ll} 1 \!\!\!\! & \!\! \text{ if } \beta<\beta^0_{sp}\\[7pt] \beta\,\frac{\rho\l(MM'-\frac{\beta-n}{\beta-n+1}M_1M_1'\r)}{(\hat h_{\tau}^n \pi_1)^2+(n-1)(\hat s_{\tau}^n \pi_{\ell})^2} \!\!\!\! & \!\! \text{ if } \beta^0_{sp}\le\beta<\beta^0_{id}\\[7pt] \frac{(1+(n-1)r^2)\rho\l(MM'-(1-r^2)M_1M_1'\r)}{\pi_{\ell}^2((\hat h_{\tau}^n)^2+(n-1)(\hat s_{\tau}^n r)^2)} \!\!\!\! & \!\! \text{ if } \beta\ge \beta_{id}^0\,.\ea\r.$$	
	We now assume $\beta\ge\beta_{id}^0 \ge \beta_{sp}^0$, i.e., all nodes are targeted under both $z^{id}$ and $z^{sp}$. In this regime, $\delta(\beta)$ is independent of $\beta$, and we simply write $\delta$. We get $$\lim\limits_{n\to+\infty}\delta=\frac{(\tau^2+\theta^2)(1+\theta^2)}{\theta^2(1+\tau)^2}\,, \quad \lim\limits_{\tau\to 1^{-}}\delta=\frac{n^2}{4(n-1)}\,.$$
	Figure \ref{fig:delta-star-robust} plots $\delta$ against $\tau\in[0.6,1)$ for stars with $n=11$, $10^2+1$, and $10^3+1$ nodes.
	We highlight that the figure depicts how much smaller $\bar\Phi_Q^{sp}(z^{sp}(\beta))$ is compared to $\bar\Phi_Q^{sp}(z^{id}(\beta))$ when $\beta>\beta_{id}^0$, showing that the solution that considers correlations (i.e. $z^{sp}(\beta)$) may be up to $250$ times better than the solution that considers idiosyncratic shocks (i.e. $z^{id}(\beta)$).
	\begin{figure}
		\centering
		\includegraphics[width=4cm]{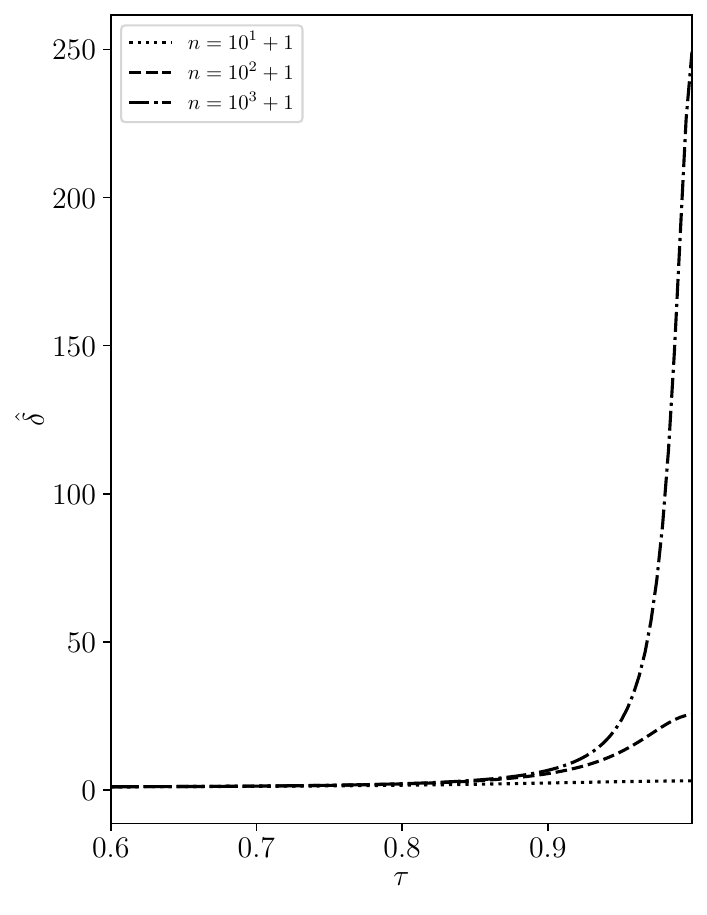}
		\caption{Ratio $\delta$ versus $\tau$ in $[0.6,1)$ in the robust problem of Example \ref{ex:star}, for $n=11$ (dotted), $n=10^2+1$ (dashed), and $n=10^3+1$ (dash-dotted).}
		\label{fig:delta-star-robust}
	\end{figure}
\end{example}

\section{Main results}\label{sec:results}
In this section we provide our main results, characterizing the solutions of problems \eqref{prob:min} and \eqref{prob:min-max} and comparing them with those provided in \cite{PartI} for the analogous problems with idiosyncratic shocks. We shall first provide the solution of the robust volatility reduction problem, since in this case we are able to provide the explicit parametrized solution for every budget $\beta\ge \beta_{\min}$. For the non-robust case, we shall characterize the structure of the solution, provide the explicit solution for large budget, and propose an algorithm to find the parametrized solution for every budget $\beta \ge \beta_{\min}$.

\subsection{Robust volatility reduction}
In this section, we shall provide the solution of the  robust volatility reduction problem \eqref{prob:min-max}. The next preliminary result characterizes the function $\bar\Phi_Q(z)$ defined in \eqref{eq:Psi}, representing the worst-case $Q$-volatility with intervention $z$.
\begin{lemma}\label{lemma:min-max} The following facts hold true:
	\begin{enumerate}
		\item[(i)] $\bar\Phi_Q(z)=\rho\l([z]^{-1}[\eta]^{-1}M'QM[\eta]^{-1}[z]^{-1}\r)\,;$
		\item[(ii)] Any $\ds K=[\eta]^{-1}uu'[\eta]^{-1}$ where $u$ is an eigenvector of $[z]^{-1}[\eta]^{-1}M'QM[\eta]^{-1}[z]^{-1}$ relative to its maximal eigenvalue, such that $u'u=1$, is a maximizer of $\Phi_Q(z, K)$.
	\end{enumerate}
\end{lemma}
\begin{proof}
	For $ \ds K\in\mbb{S}^+_{\eta}$, $[\eta]K[\eta]$ is a positive semidefinite symmetric matrix with trace bounded above by $1$ due to \eqref{eq:S_eta}.
	We can consider its spectral decomposition $$[\eta]K[\eta]=\sum\limits_{h=1}^n\lambda_hu_hu_h'\,,$$ where $0\leq \lambda_1\leq\dots \lambda_n$ are the eigenvalues of $[\eta]K[\eta]$ with corresponding eigenvector $u_h$ such that $u_h'u_h=1$.
	Moreover, $\sum_h\lambda_h\leq 1$.
	Using \eqref{PhiQ-intervention-general} we get $$\ba{lll} \Phi_Q(z,K)
	& = &\tr(W[z]^{-1}K[z]^{-1}) \\[5pt]
	& = & \sum_h\lambda_h\tr(W[z]^{-1}[\eta]^{-1} u_hu_h' [\eta]^{-1}[z]^{-1})\\[5pt]
	&=& \sum_h\lambda_h u_h' [z]^{-1} [\eta]^{-1}W[\eta]^{-1} [z]^{-1} u_h\\[5pt]
	&\leq& \rho([z]^{-1} [\eta]^{-1}W[\eta]^{-1} [z]^{-1})\,,
	\ea$$
	where the inequality is an equality if and only if  $ \sum_h\lambda_h=1$ and $\lambda_h\neq 0$ implies that $u_h$ is an eigenvector of $[z]^{-1} [\eta]^{-1}W[\eta]^{-1} [z]^{-1}$ relative to its maximal eigenvalue.
	This proves both results.
	\qed\end{proof}

We now introduce two assumptions and illustrate sufficient conditions for them to hold.
\begin{assumption}\label{ass:Q}
The matrix $Q$ is \emph{completely positive}, namely, it can be written in the form $Q = \xi '\xi$ for some matrix $\xi$ in $\R_+^{m \times n}$ that does not have zero rows.
\end{assumption}

The assumption that $\xi$ has no zero rows is without loss of generality. Indeed, if $\xi$ in $\R^{m \times n}_+$ has some zero rows, we can define the matrix $\hat \xi$ in $\R^{\hat m \times n}$ with $\hat m < m$ obtained by removing those rows, satisfying $Q = \xi'\xi = \hat \xi' \hat \xi$. 
\begin{remark}\label{remark:xi}
Completely positive matrices appear in various branches of pure and applied mathematics \cite{Berman1988} ranging from combinatorics to statistics. In dimension $n\geq 5$, they form a proper convex subcone of the positive semidefinite matrices that are also entrywise non-negative (in the literature sometimes named \emph{doubly non-negative}). The parameter $m$ cannot in principle be confined to be (less than or equal to) $n$. However, all our examples will be such.
Two basic examples satisfy Assumption~\ref{ass:Q}: the diagonal matrices $Q = [\delta]$ for a vector $\delta$ in $\R^n$ such that $\delta_i \ge 0$ for all $i$, with $\xi$ being the diagonal matrix with $\delta^{1/2}$ on the diagonal, whose
rows corresponding to indices $i$ for which $\delta_i=0$ are deleted;
the rank-$1$ matrices $Q = \gamma \gamma'$ where $\gamma \ge 0$ in $\R^n$, with $\xi = \gamma'$ being a non-zero row vector.
\end{remark}

\begin{assumption}\label{ass:H}
The matrix $Q$ admits a decomposition $Q=\xi'\xi$ as in Assumption~\ref{ass:Q} such that $\xi M$ is entrywise positive or, equivalently, $H:=\xi M[\eta]^{-1}$ in $\R^{m \times n}$ is entrywise positive.
\end{assumption}

The next result provides sufficient conditions under which Assumption \ref{ass:H} holds.
\begin{proposition}\label{prop:H}
Let $A$ be irreducible and non-negative, and let $Q$ satisfy Assumption \ref{ass:Q}. Then, $H$ satisfies Assumption \ref{ass:H}.
\end{proposition}
\begin{proof}
Since $A$ is Schur-stable and irreducible $M = \sum_{k=0}^{\infty} A^k$ is entrywise positive. Since $\xi$ is non-negative and has no zero rows, $(\xi M)_{ij}=\sum_k\xi_{ik}M_{kj}>0$ for every $i,j$. Since $\eta$ is positive, also $H$ is positive. \qed
\end{proof}

Assumption~\ref{ass:H} may hold also when $A$ has negative entries, as illustrated in the next example.

\begin{example}
Consider the network with $n=3$ nodes and interaction matrix
$$A=\begin{pmatrix}0&\frac12&\frac12\\[2pt] \frac12&0&-c\\[2pt] \frac12&-c&0\end{pmatrix},\qquad c>0\,,$$
in which nodes $2$ and $3$ interact negatively with each other and positively with node $1$. The matrix $A$ is Schur stable for $c<1/2$, and a direct computation shows that $M$ is entrywise positive if and only if $c<1/4$: in this case, the negative direct effect between nodes $2$ and $3$ is dominated by the positive indirect effect through node $1$. Hence, for every $c<1/4$, Assumption~\ref{ass:H} holds for every matrix $Q$ satisfying Assumption~\ref{ass:Q}, although $A$ is not entrywise non-negative.
\end{example}

%
%
%
To formally establish the main result of this section, given a matrix $Q$ satisfying Assumption \ref{ass:Q} and such that $H$ satisfies Assumption \ref{ass:H}, it will prove useful defining the vector \be\label{eq:tilde_omega}
\bar\omega=([\alpha]^{-1}H'H\alpha)^{\frac12} \in \R_{++}^{n}\,.
\ee
Note that, although the decomposition $Q = \xi'\xi$ may not be unique, the matrix $H'H$ and, consequently, the vector $\bar\omega$, are always unique, since $$H'H = [\eta]^{-1} M' \xi' \xi M [\eta]^{-1} = [\eta]^{-1} M' Q M [\eta]^{-1}\,.$$ 
\begin{remark}\label{remark:K}
	Lemma \ref{lemma:min-max} does not require any additional assumption on $A$ and $Q$. However, if $Q$ satisfies Assumption \ref{ass:Q} and $H$ satisfies Assumption \ref{ass:H}, then $[z]^{-1}[\eta]^{-1}M'QM[\eta]^{-1}[z]^{-1} = [z]^{-1}H'H[z]^{-1}$ is an entrywise-positive matrix and its dominant eigenvector $u$ is always positive due to Perron--Frobenius theorem. Hence, the optimal covariance matrix $K = [\eta]^{-1}uu'[\eta]^{-1}$ designed by the adversary is unique and has all positive entries. This is in contrast with the optimal choice of the adversary when the shocks are constrained to be idiosyncratic: as shown in \cite[Lemma 2]{PartI}, in such a case, it is always optimal for the adversary to concentrate all its effort on the nodes that maximize a certain centrality measure. 
\end{remark}

The following technical result will prove useful to characterize the solution of the robust intervention problem.

\begin{lemma}\label{lemma:derPsi}
Consider a Schur stable interaction matrix $A$ and a matrix $Q$ satisfying Assumption \ref{ass:Q} and such that Assumption \ref{ass:H} holds true. Then, $\bar\Phi_Q(z)$ is differentiable and 
\be\label{Psi derivative} \frac{\partial}{\partial z_i}\bar\Phi_Q(z)=-2(H_i' v(z))^2 z_i^{-3} < 0\ee
for every $i$ in $\mc V$ and $z$ in $\R_{++}^n$, where $v(z)$ is the positive eigenvector with $2$-norm equal one of $H[z]^{-2}H'$, associated to the dominant eigenvalue $\bar\Phi_Q(z)$, and $H_i$ is the $i$-th column of $H$.
\end{lemma}
\begin{proof}
	The proof is provided in Section \ref{sec:problem_properties2}. \qed
\end{proof}

Note that, although $H$ and $v(z)$ depend on the choice of the decomposition $Q=\xi'\xi$, the right-hand side of \eqref{Psi derivative} does not, since it is the derivative of $\bar\Phi_Q(z)$, which by Lemma~\ref{lemma:min-max}(i) depends on $Q$ only. 

\begin{theorem}\label{thm:volatility_robust}
	Consider a Schur stable interaction matrix $A$ and a matrix $Q$ satisfying Assumption \ref{ass:Q} and such that Assumption \ref{ass:H} holds true. 
	Then, given two positive vectors $\alpha$ and $\eta$ in $\R^n$, the optimal solution of the robust $Q$-volatility reduction problem \eqref{prob:min-max} is unique and continuous for every $\beta \ge \beta_{\min}$. Let $z^*(\beta)$ in $\R^n$ denote such solution and let 
	$$
	\mc A_\beta = \{i \in \mc V: z_i^*(\beta)>1\}$$
	denote the set of active nodes under the optimal protection vector $z^*(\beta)$.
	Then:
	
	(i) if $\beta\ge\beta^0 = \max\limits_{i=1,2,\dots,n}\,\frac{\|[\alpha]\bar\omega\|^2_2}{\bar\omega_i^2}$, then \be\label{eq:rob_high}z^*(\beta)=\frac{\bar\omega}{\|[\alpha]\bar\omega\|_2}\sqrt{\beta}\,.\ee
	
	(ii) $z^*(\beta)$ is non-decreasing in $\beta$ componentwise;
	
	(iii) there exists a finite sequence of points
	$$\beta^0>\beta^1>\dots>\beta^s=\beta_{\min}$$ and subsets $\mc V\supsetneq\mc A^{0}\supsetneq \mc A^1\supsetneq\dots\supsetneq\mc A^{s-1}$ such that
	$$\mc A_\beta\!=\!\l\{\ba{ll}
	\mc V \!\! & \!\! \hbox{if}\; \beta>\beta^0\\ 
	\mc A^k\; \!\! & \!\! \hbox{if}\; \beta^{k+1}<\beta\le\beta^{k},\; k=0,\dots,s-1\,; \ea\r.$$
	
	(iv) For $\beta$ in $(\beta_{\min}, \beta^0]$, let $\mc A = \mc A_\beta \subsetneq \mc V$ be the optimal set of active nodes and $\mc C = \mc C^{\mc A_\beta}$ be its complementary set, and let $\alpha^{\mc A}$ and $\alpha^{\mc C}$ be the restriction of $\alpha$ on $\mc A$ and $\mc C$, respectively. Then, the optimal intervention is $$z^*(\beta) = (\bar\omega^{*\mc A}(\bar\zeta^{-1}(\beta)),\1_{\mc C})\,,$$ where $\bar\omega^{*\mc A}: (\rho(H_{\mc C}H_{\mc C}'),+\infty) \to \R_{+}^{\mc A}$ is defined by
	\be\label{eq:omega_1thm} \bar\omega^{*\mc A}(\mu)=[\alpha^{\mc A}]^{-\frac12}(H_{\mc A}'(\mu\mathbf I-H_{\mc C}H_{\mc C}')^{-1}H_{\mc A} \alpha^{\mc A})^{\frac12}\,,\ee
	and $\bar\zeta: (\rho(H_{\mc C}H_{\mc C}'),+\infty) \to (\beta_{\min}^{\mc C},+\infty)$ is a decreasing function defined by
	\be\label{eq:beta_lambdathm}
	\bar\zeta(\mu) = \beta_{\min}^{\mc C} + (\alpha^{\mc A})'H_{\mc A}'(\mu\mathbf I-H_{\mc C}H_{\mc C}')^{-1}H_{\mc A} \alpha^{\mc A},\ee
	with $\beta_{\min}^{\mc C} = \sum_{i \in \mc C} \alpha_i^2$\,.
	
\end{theorem}	

\begin{proof}
	The proof is deferred to Section \ref{sec:monotonicity2}. \qed
\end{proof}

Theorem \ref{thm:volatility_robust} states that, when $\beta > \beta^0$, all nodes are protected proportionally to $\bar\omega$. As $\beta$ decreases, the set of active nodes decreases monotonically and, for every set of active nodes, the solution may be found by item (iv). In particular, \eqref{eq:omega_1thm} gives the optimal intervention parametrized by $\mu$ for a given set of active nodes, while \eqref{eq:beta_lambdathm} determines the associated budget $\bar\zeta(\mu)$. Based on this theorem, we provide an algorithm to find the exact parametrized solution $z^*(\beta)$ for every $\beta \ge \beta_{\min}$.

\subsubsection{Algorithm}\label{alg_rob}
Compute $$\beta^0 = \max\limits_{i=1,2,\dots,n}\,\frac{\|[\alpha]\bar\omega\|^2_2}{\bar\omega_i^2}\,,$$
and set $$z^*(\beta)=\frac{\bar\omega}{||[\alpha]\bar\omega||_2}\sqrt{\beta}\,, \quad \forall \beta \ge \beta^0\,.$$
Then, set $\mc A^{0} = \mc A_{\beta^{0}}$. From there on, for every $k = 0,\dots,s-1$, set $\mc C^k = \mc V \setminus \mc A^k$, compute $\bar\omega^{*\mc A^k}(\mu)$ for every $\mu > \rho(H_{\mc C^k} H_{\mc C^k}'$) by \eqref{eq:omega_1thm}, and set
$$
\bar \mu^{k} = \sup\{\mu > \rho(H_{\mc C^{k}}H_{\mc C^{k}}') \;|\; \bar\omega^{*\mc A^k}_i(\mu)>1 \ \forall i\in \mc A^k\}\,,
$$
$$
\underline \mu^k = 
\begin{cases}
	\mu: \bar\omega^{*\mc A^k}(\mu) = \bar\omega^{*\mc A^{k-1}}(\bar \mu^{k-1})_{|\mc A^k} \quad & \text{if} \ k>0 \\
	\mu: \bar\omega^{*\mc A^k}(\mu) = z^*(\beta^0)_{|\mc A^k}& \text{if} \ k = 0\,;
\end{cases}
$$
set
$$z^*(\bar\zeta(\mu))=(\bar\omega^{*\mc A^k}(\mu),\1_{\mc C^k})\,, \quad \forall \mu \in (\underline\mu^{k},\bar\mu^{k}]\,,$$
corresponding to $z^*(\beta)$ in the interval $[\beta^{k+1},\beta^k)$, since $\bar\zeta(\underline\mu^k) = \beta^k$ and $\bar\zeta(\bar\mu^k) = \beta^{k+1}$ by construction; then, update the set of active nodes $$
\mc A^{k+1} = \{i \in \mc A^k: \bar\omega_i^{*\mc A^k}(\bar\mu^{k}) > 1\}\,.$$
The algorithm terminates after returning the solution in the interval $[\beta^{s},\beta^{s-1})$, with $\beta^s = \beta_{\min}$, thus returning the optimal protection vector $z^*(\beta)$ for every $\beta \ge \beta_{\min}$.
%
%

\subsection{Optimal volatility reduction}\label{sec:non_robust_thm}

In this section, we shall provide the solution of the  optimal volatility reduction problem \eqref{prob:min} under the following standing assumption on the matrix $\Omega$ defined in \eqref{eq:Omega}.

\begin{assumption}\label{ass:omega}
	The matrix $\Omega$ in $\R^{n \times n}$ is positive definite and entrywise non-negative.
\end{assumption}

Assumption \ref{ass:omega} has two fundamental consequences on the properties of the $Q$-volatility, which will be formally established in Lemma \ref{lemma:volatility-intervention}. First, $\Phi_Q(z)$ is strictly convex, ensuring the uniqueness of the solution of the optimal volatility reduction problem formalized in this section. Second, $\Phi_Q(z)$ is decreasing in every entry of the intervention $z$, ensuring that larger protection vectors yield smaller $Q$-volatility. 

The next result, whose proof is deferred to the Appendix, provides sufficient conditions for $\Omega$ to satisfy Assumption \ref{ass:omega}.

\begin{proposition}\label{prop:Omega1}
Let $A$ be irreducible and assume that
\begin{enumerate}
\item[(i)] $K, A, Q$ are entrywise non-negative.
\item[(ii)] One of the following two conditions holds: 
\begin{enumerate}
\item[(a)] $K$ is positive definite, $Q$ is positive semidefinite;
\item[(b)] $K$ is positive semidefinite and $K_{ii}>0$ for all $i$, $Q$ is positive definite.
\end{enumerate}
\end{enumerate}
Then, $\Omega$ satisfies Assumption \ref{ass:omega}.
%
\end{proposition}
\begin{proof}
See the Appendix. \qed
\end{proof}
\begin{remark} Under the assumption that the matrix $A$ is non-negative and irreducible, there are two important cases satisfying the assumptions of Proposition \ref{prop:Omega1} and that deserve to be highlighted. The first one is when $Q=[\delta]$ for some positive vector $\delta$ leading to a $Q$-volatility that represents an aggregate weighted variance of the equilibrium vector $x$ (see formula (8) in \cite{PartI}). In such a case, Proposition \ref{prop:Omega1} implies that any shock $w$ with arbitrary non-negative correlations and that is active on every node (i.e., $K_{ii}=\E[w_i^2]>0$ for all $i$)  leads to an $\Omega$ that satisfies the key Assumption \ref{ass:omega}. If in addition $K$ is positive definite, then $\delta$ is allowed to admit also zero entries. The second case is when $Q=\gamma\gamma'$ for some $\gamma\in\R^n_+$ which instead leads to a $Q$-volatility that represents the variance of an equilibrium aggregate (see formula (9) in \cite{PartI}). In this case, Proposition \ref{prop:Omega1} implies that any shock $w$ with arbitrary non-negative correlations and a full rank correlation matrix leads again to an $\Omega$ that satisfies the key Assumption \ref{ass:omega}. 
\end{remark}

To characterize the solutions of \eqref{prob:min}, we denote by $\hat\omega$ in $\R^{n}$ the positive vector that solves the non-linear system
\be\label{eq:bar_omega}
[\alpha]^2 \hat\omega = [\hat\omega]^{-2} \Omega \hat\omega^{-1}\,.
\ee 
Under Assumption \ref{ass:omega} such vector is unique, as established by the next result.
\begin{lemma}\label{lemma:bar_omega}
Let Assumption \ref{ass:omega} hold true. Then, given a positive vector $\alpha$ in $\R^n$, there exists a unique positive $\hat\omega$ in $\R^{n}$ that satisfies \eqref{eq:bar_omega}.
\end{lemma}
\begin{proof}
The proof is deferred to Section \ref{sec:monotonicity1}. \qed
\end{proof}

As shown in detail in Section \ref{sec:monotonicity1}, the uniqueness of $\hat\omega$ follows from the fact that $\hat\omega$ is the unique minimizer of the strictly convex function $\omega \mapsto \Phi_Q(\omega) + \sum_{i} \alpha_i^2 \omega_i^2$ on $\R^n_{++}$.

The following result extends the one presented in \cite{cianfanelli2026cdc} for $Q=I$.

\begin{theorem}\label{thm:volatility}
Let Assumption \ref{ass:omega} hold true. Then, given a positive vector $\alpha$ in $\R^n$,
the solution of the optimal volatility reduction problem \eqref{prob:min} is unique and continuous for every $\beta \ge \beta_{\min}$. Let $z^*(\beta)$ in $\R^n$ denote such solution and let 
$$
\mc A_\beta = \{i \in \mc V:  z_i^*(\beta)>1\}\,,$$
denote the set of active nodes under the optimal protection vector $z^*(\beta)$. Then:

(i) if $\beta\ge\beta^0 = \max\limits_{i=1,2,\dots,n}\,\frac{\|[\alpha]\hat\omega\|^2_2}{\hat\omega_i^2}$, then \be\label{eq:high}z^*(\beta)=\frac{\hat\omega}{||[\alpha]\hat\omega||_2}\sqrt{\beta}\,;\ee

(ii) $z^*(\beta)$ is non-decreasing in $\beta$ componentwise;

(iii) there exists a finite sequence of points
$$\beta^0>\beta^1>\dots>\beta^s=\beta_{\min}$$
and subsets $\mc V\supsetneq\mc A^{0}\supsetneq \mc A^1\supsetneq\dots\supsetneq\mc A^{s-1}$ such that
$$\mc A_\beta\!=\!\l\{\ba{ll}
\mc V \!\! & \!\! \hbox{if}\; \beta>\beta^0\\ 
\mc A^k\; \!\! & \!\! \hbox{if}\; \beta^{k+1}<\beta\le\beta^{k},\; k=0,\dots,s-1\,; \ea\r.$$

(iv) For $\beta$ in $(\beta_{\min},\beta^0]$, let $\mc A = \mc A_\beta \subsetneq \mc V$ be the optimal set of active nodes and $\mc C = \mc C^{\mc A_\beta}$ be its complementary set, and let $\alpha^{\mc A}$ and $\alpha^{\mc C}$ be the restriction of $\alpha$ on $\mc A$ and $\mc C$, respectively. Then, the optimal intervention vector is $$z^{*}(\beta) = (\hat\omega^{*\mc A}(\hat\zeta^{-1}(\beta)),\1_{\mc C})\,,$$ where $\hat\omega^{*\mc A}: \R_{++} \to \R_{+}^{\mc A}$ is defined by $\hat\omega^{* \mc A}(\lambda) = y(\lambda)$, where $y$ is the unique solution of the non-linear system 
\be\label{eq:y}\lambda [\alpha^{\mc A}]^2 y(\lambda) = [y(\lambda)]^{-2}(\Omega_{\mc A\times \mc A} y^{-1}(\lambda)+\Omega_{\mc A\times \mc C}\1)\,,\ee
and $\hat\zeta: \R_{++} \to \R_{++}$ is a decreasing function defined by
$$
\hat\zeta(\lambda) = \beta_{\min}^{\mc C} + \sum_{i \in \mc A} \alpha_i^2 (\hat\omega^{*\mc A}_i(\lambda))^2\,,
$$
with $\beta_{\min}^{\mc C} = \sum_{i \in \mc C} \alpha_i^2$\,.
Moreover,
\be\label{eq:derivative_wthm}
\!\!\!\frac {\de y(\lambda)}{\de \lambda} = -(3\lambda)^{-1} \big(I+\bar U^{\mc A}_\lambda (y(\lambda))\big)^{-1}y(\lambda)<0\,,
\ee 
with $\bar U^{\mc A}_\lambda: \R_{++}^{\mc A} \to \R_{+}^{\mc A \times \mc A}$ defined by 
\be\label{eq:barU}
\bar U^{\mc A}_\lambda(\omega)=(3\lambda)^{-1}[\alpha^{\mc A}]^{-2}[\omega]^{-2}\Omega_{\mc A \times \mc A}[\omega]^{-2}\,.
\ee
\end{theorem}

\begin{proof}
The proof is deferred to Section \ref{sec:monotonicity1}. \qed
\end{proof}



In contrast with the robust volatility reduction problem, an explicit solution for the optimal volatility reduction problem is not available unless $\beta \ge \beta^0$. Nonetheless, for lower budget, we are given a differential equation describing how $\hat \omega^{*\mc A}(\lambda)$ varies with $\lambda$ given the set of active nodes $\mc A$. This allows us to define an algorithm to find the parametrized solution $z^*(\beta)$ for every $\beta \ge \beta_{\min}$. 

\subsubsection{Algorithm}\label{alg}
Find $\hat\omega$ satisfying \eqref{eq:bar_omega}. Then, compute $$\beta^0 = \max\limits_{i=1,2,\dots,n}\,\frac{\|[\alpha]\hat\omega\|^2_2}{\hat\omega_i^2}$$
and set $$z^*(\beta)=\frac{\hat\omega}{||[\alpha]\hat\omega||_2}\sqrt{\beta}\,, \quad \forall \beta \ge \beta^0\,.$$
Then, set $\mc A^{0} = \mc A_{\beta^{0}}$.
From there on, for every $k = 0,\dots,s-1$, set $\mc C^k = \mc V \setminus \mc A^k$, and, using \eqref{eq:y}, for an arbitrary $i$ in $\mc A^k$, determine
$$
\underline\lambda^k = \alpha_i^{-2}(z_i^*(\beta^k))^{-3}\big(\Omega_{i \times \mc A^k} (z^*(\beta^k)_{|\mc A^k})^{-1} + \Omega_{i \times \mc C^k} \1_{\mc C^k}\big)\,;
$$ 
then, find numerically by \eqref{eq:derivative_wthm} the solution $$\hat\omega^{*\mc A^k}(\lambda)\,, \quad \forall \lambda \ge \underline  \lambda^{k}\,,$$
with boundary condition
$$
\hat\omega^{*\mc A^k}(\underline \lambda^k) =
\begin{cases} 
\hat\omega^{*\mc A^{k-1}}(\bar \lambda^{k-1})_{|\mc A^k} \quad & \text{if} \ k > 0\\
z^*(\beta^0)_{|\mc A^k}& \text{if} \ k = 0\,,
\end{cases}
$$ 
define
$$
\bar \lambda^k = \sup\{\lambda > \underline\lambda ^{k}\;|\; \hat\omega^{*\mc A^k}_i(\lambda)>1 \ \forall i\in \mc A^k\}\,,
$$
and let $$z^*(\hat\zeta(\lambda))=(\hat\omega^{*\mc A^k}(\lambda),\1_{\mc C^k})\,, \quad \forall \lambda \in (\underline\lambda^{k},\bar\lambda^{k}]\,,$$
corresponding to $z^*(\beta)$ in the interval $[\beta^{k+1},\beta^k)$ since $\hat\zeta(\underline\lambda^k) = \beta^k$ and $\hat\zeta(\bar\lambda^k) = \beta^{k+1}$ by construction; then, update the set of active nodes $$
\mc A^{k+1} = \{i \in \mc A^k: \hat\omega_i^{*\mc A^k}(\bar\lambda^{k}) > 1\}\,.$$
The algorithm terminates after returning the solution in the interval $[\beta^{s},\beta^{s-1})$, with $\beta^s = \beta_{\min}$, thus returning the optimal protection vector $z^*(\beta)$ for every $\beta \ge \beta_{\min}$.

\subsection{Comments on the optimal interventions}
In our companion paper \cite{PartI}, it was demonstrated that when the shocks impacting the network are idiosyncratic, the $Q$-target centrality $\pi$ (defined as $\pi_i=\sqrt{(M'QM)_{ii}}$) provides a sufficient statistic for addressing both the $Q$-volatility problem and its robust variant. In particular, the solutions are always unique and of water-filling type. Specifically, the optimal protection vector is monotone in the budget $\beta$: if $\beta$ is larger than a threshold $\beta^0$, the system planner should allocate resources across all nodes proportionally to a quantity that considers the centrality measure $\pi$, as well as the cost of unitary intervention of the nodes and the variance of the nodes' shocks; as $\beta$ decreases, the set of active nodes (i.e., nodes $i$ with $z_i>1$) decreases monotonically. Theorem \ref{thm:volatility_robust} and Theorem \ref{thm:volatility} show that the solutions of the two problems in case of correlated shocks are still unique, continuous and monotone. As in the case of idiosyncratic shocks, for both problems the solution for high budget allocates the intervention proportionally to a centrality measure. However, in contrast with the idiosyncratic case, two different notions of centrality measure are needed to determine the solution with high budget of the two problems. Furthermore, such centrality measures alone no longer determine the optimal intervention when some nodes are non-active, and the solution must be iteratively recomputed whenever the set of active nodes varies as the budget decreases. This implies that in the presence of correlations the solutions are no longer of water-filling type, as explained in the following sections and confirmed by the following examples.

\subsubsection{Optimal volatility reduction}
Theorem \ref{thm:volatility} generalizes \cite[Theorem 1]{PartI} to non-diagonal covariance matrices $K$. Indeed, if $K$ is diagonal, $\hat\omega_i = \sqrt{\pi_i \sigma_{i} / \alpha_i}$, with $\pi_i = \sqrt{(M'QM)_{ii}}$ and $\sigma^2_i = K_{ii}$, i.e., $\hat\omega$ reduces to the vector $\omega$ defined in \cite{PartI}. Hence, the solution of the optimal volatility reduction problem \eqref{prob:min} provided in Theorem \ref{thm:volatility}(i) when $\beta \ge \beta^0$ reduces to the solution provided in \cite[Theorem 1]{PartI} in case of idiosyncratic shocks. Furthermore, $\Omega$ is diagonal if $K$ is diagonal, thus implying that in case of idiosyncratic shocks $\hat\omega^{*\mc A}(\lambda) \propto \hat\omega_{|\mc A}$ for every $\mc A \subset \mc V$.
This shows that in such a case $\hat\omega$ is sufficient to rank all nodes and to characterize the parametrized solution $z^*(\beta)$ for every $\beta \ge \beta_{\min}$, consistently with our previous findings. 

In contrast, the quantity $\hat\omega$, which describes the optimal allocation when the budget is large, is insufficient to rank the nodes in presence of correlated shocks and the solution of the problem is no longer of water-filling type. For simplicity, assume now that $\alpha_i = 1$ for every $i = 1,\dots,n$. It follows from \eqref{PhiQ-intervention-general} that 
$\partial \Phi_Q(\1)/\partial z_i = - 2 \sum_{j} \Omega_{ij}$,
hence, the first nodes to be activated are the ones with largest degree on the undirected network with weight matrix $\Omega$. On the other hand, for sufficiently large budget, all nodes are protected proportionally to $\hat\omega$ defined in \eqref{eq:bar_omega}. The two quantities in general differ, hence the nodes that are activated first as the budget increases from $\beta_{\min}$ may differ from those with highest protection in the large budget regime, implying that the optimal intervention is no longer of water-filling type. This fact will be illustrated by Example \ref{ex:nonrobust}.

\subsubsection{Robust volatility reduction}
In contrast with the optimal volatility reduction problem, the robust volatility reduction problem with correlated shocks is not a generalization of the analogous problem with idiosyncratic shocks studied in \cite{PartI}. Indeed, as observed in Remark \ref{remark:K}, for the adversary it is always optimal to introduce positive correlations among shocks. When the budget is large, i.e., $\beta > \beta^0$, the intervention is distributed across all nodes proportionally to $\bar\omega_i$. Assume for simplicity that $\alpha_i = \eta_i = 1$ for every node $i$. In such a case,
$$
\bar\omega^2 = H'H\1 = M'\xi'\xi M \1 = M'QM \1 = W\1\,, 
$$
namely, the intervention is proportional to the square root of the degree of the undirected network with weight matrix $W$. On the other hand, when the budget is increased from $\beta_{\min}$, the first nodes to be activated can be found as follows. Since the planner aims to minimize $\bar\Phi_Q(z)$, the first nodes to be activated coincide by Lemma \ref{lemma:derPsi} with nodes $i$ that maximize $(H_i'v)^2$, where $v$ is the dominant eigenvector with $2$-norm equal one of the positive matrix $HH'$. It then follows from Perron--Frobenius theorem that $v$ is strictly positive, hence the first nodes $i$ must maximize $H_i'v$. Now, note that, since $
HH'v = \bar\Phi_Q(\1) v,
$
then
$$
WH'v = H'HH'v = \bar\Phi_Q(\1) H'v\,.
$$
Hence, $H'v$ is a positive eigenvector of $W$, and, by Perron--Frobenius theorem, it is the dominant eigenvector of $W$, corresponding to eigenvalue $\bar\Phi_Q(\1)$. This proves that the first nodes to be activated are those with maximal eigenvector centrality on the network described by the weight matrix $W$. In general, nodes with larger eigenvector centrality do not coincide with nodes with highest degree, showing that the solutions of the robust volatility reduction problem are not of water-filling type in general. This fact will be illustrated in the following Example \ref{ex:robust}.

\subsection{Examples}
The following examples analyze the structure of the solutions, showing that the water-filling type solution is generally lost in the presence of correlated shocks.

\begin{example}\label{ex:nonrobust}
	Consider the complete undirected network with $n=4$ nodes and interaction matrix
	$A=(\1\1'-I)/6$, and let $Q=\1\1'$, i.e., the system planner aims at reducing the variance of the aggregate equilibrium $\1'x$. Since $A$ is regular, $M'\1=2\,\1$, and hence $W=M'QM=4\,\1\1'$, so that $\Omega=K\circ W=4K$. In other words, the network treats all nodes symmetrically, and the
	optimal intervention is entirely determined by the shocks' covariance matrix, which we set to
	\[
	K=\begin{pmatrix}
		23&0&0&0\\
		0&16&2.5&2.5\\
		0&2.5&1&0\\
		0&2.5&0&1
	\end{pmatrix}.
	\]
	That is, node $1$ is hit by a large idiosyncratic shock, whereas the shock on node $2$ is
	slightly smaller but positively correlated with the small shocks on nodes $3$ and $4$.
	Since $K$ is positive definite and entrywise non-negative, Proposition~\ref{prop:Omega1}(ii)(a)
	ensures that Assumption~\ref{ass:omega} holds true, so that Theorem~\ref{thm:volatility}
	applies. We let $\alpha_i=1$ for every $i$.
	Table~\ref{tab:ex-nonrobust} reports, for every node, the degree $(\Omega\1)_i$ on the
	network with weight matrix $\Omega$, the entry $\hat\omega_i$ of the solution
	of \eqref{eq:bar_omega}.
	\begin{table}[t]
		\centering
		\caption{Degree in $\Omega$ and entries of $\hat\omega$ 
		for Example~\ref{ex:nonrobust}.}
		\label{tab:ex-nonrobust}
		\begin{tabular}{lcccc}
			\hline
			node $i$ & $1$ & $2$ & $3$ & $4$\\
			\hline
			$(\Omega\1)_i$ & $\mathbf{92}$ & $84$ & $14$ & $14$\\
			$\hat\omega_i$ & $3.10$ & $\mathbf{3.16}$ & $1.76$ & $1.76$\\
			\hline
		\end{tabular}
	\end{table}
	For sufficiently high budget the optimal intervention is
	proportional to $\hat\omega$ by Theorem~\ref{thm:volatility}(i), so that node $2$ receives the
	largest intervention. However, the first node to be targeted as $\beta$ exceeds
	$\beta_{\min}=4$ is node $1$, which maximizes the degree over the network with weight matrix $\Omega$.
\end{example}

\begin{example}\label{ex:robust}
	Consider the simple network with $n=5$ nodes and interaction matrix
	\[
	A=\frac14\begin{pmatrix}
		0&1&0&0&0\\
		1&0&1&0&0\\
		0&1&0&1&1\\
		0&0&1&0&0\\
		0&0&1&0&0
	\end{pmatrix}\,.
	\]
	Assume that $\alpha_i=\eta_i=1$ for every $i$, and let $Q=[(3,0,2,0,0)]$,
	i.e., the system planner is concerned with the volatility of nodes $1$ and $3$ only. $A$ is non-negative and irreducible
	and $Q$ satisfies Assumption~\ref{ass:Q} with 
	$$
	\xi = \left(\ba{ccccc} \sqrt 3 & 0 & 0 & 0 & 0 \\
	0 & 0 & \sqrt 2 & 0 & 0\ea \right)\,,
	$$ 
	so that Assumption \ref{ass:H} is satisfied due to Proposition \ref{prop:H} and Theorem~\ref{thm:volatility_robust} applies.
	Table~\ref{tab:ex5} reports, for every node, the entry $\bar\omega_i=\sqrt{(W\1)_i}$,
	i.e., the square root of its degree on the network with weight matrix $W=M'QM$, and the entry $u_i$ of the
	normalized dominant eigenvector of $W$.
	\begin{table}[t]
		\centering
		\caption{Entries of $\bar\omega$ and eigenvector centrality in $W$ for Example~\ref{ex:robust}.}
		\label{tab:ex5}
		\begin{tabular}{lccccc}
			\hline
			node $i$ & $1$ & $2$ & $3$ & $4$ & $5$\\
			\hline
			$\bar\omega_i$ & $2.27$ & $1.67$ & $\mathbf{2.45}$ & $1.22$ & $1.22$\\
			$u_i$ & $\mathbf{0.67}$ & $0.32$ & $0.63$ & $0.16$ & $0.16$\\
			\hline
		\end{tabular}
	\end{table}
	For sufficiently high budget, the optimal intervention is
	proportional to $\bar\omega$ by Theorem~\ref{thm:volatility_robust}(i), so that the hub, which has the
	largest degree in $W$, is the most protected node. However, the first node to be targeted as
	$\beta$ exceeds $\beta_{\min}=5$ is node $1$, which maximizes the eigenvector centrality $u_i$. This example shows that, in contrast with the case of idiosyncratic
	shocks studied in~\cite{PartI}, a single centrality measure does not determine the order in
	which nodes are targeted, and hence the optimal robust intervention does not have a
	water-filling structure.
\end{example}



\section{Proofs}\label{sec:proofs4}
In this section we develop the proofs of Theorem \ref{thm:volatility_robust} and Theorem \ref{thm:volatility}. The outline of the proofs is the following. We first show in Section \ref{sec:problem_properties1}-\ref{sec:problem_properties2} that, under suitable assumptions, both the optimal volatility reduction problem \eqref{prob:min} and the robust volatility reduction problem \eqref{prob:min-max} consist of the minimization on a compact convex set of a strictly convex differentiable function with some additional common properties (Lemma \ref{lemma:volatility-intervention}-\ref{lemma:Psi properties}). We then analyze the properties of this class of optimization problems in Section \ref{sec:convex-general}. In particular, Proposition~\ref{prop:Lagr} provides the solution $z^{\mc A}(\beta)$ of the optimization problem as a function of budget $\beta$ for a given set of active (i.e., nodes $i$ with $z_i>1$) nodes $\mc A$. Proposition \ref{prp:technical} states that, if $z^{\mc A}(\beta)$ is continuous and non-decreasing in $\beta$ for every set $\mc A$, then the solution of the optimization problems are globally continuous and non-decreasing in $\beta$. As a consequence, Corollary \ref{corol:final} determines the structure of the solutions of this class of problems. It is then left to prove that, for a given set of active nodes $\mc A$, the solutions of \eqref{prob:min} and \eqref{prob:min-max} are continuous and non-decreasing in the budget, so that Corollary \ref{corol:final} applies. This is the subject of Sections \ref{sec:monotonicity1}-\ref{sec:monotonicity2}, which conclude the proof.

\subsection{Properties of the optimal volatility reduction problem}\label{sec:problem_properties1}

In this section we analyze the properties of the optimal volatility reduction problem \eqref{prob:min} under Assumption \ref{ass:omega}.

\begin{lemma}\label{lemma:volatility-intervention} Let Assumption \ref{ass:omega} hold true. Then, the $Q$-volatility $\Phi_Q(z)$ defined in \eqref{PhiQ-intervention-general} satisfies the following properties:
	\begin{enumerate}
		\item[(i)] $\Phi_Q(z)$ is strictly convex;
		\item[(ii)] there exists $b>0$ such that 
		$\Phi_Q(z)\leq b\|z^{-1}\|^2_2$
		for every $z$ in $\R_{++}^n$;
		\item[(iii)]
		$\lim_{z \to \partial \mathbb{R}^n_{+}} \Phi_Q(z) = +\infty\,;$
		\item[(iv)] $\Phi_Q(z)$ is differentiable and \be\label{eq:derivative}\frac {\partial}{\partial z_i} \Phi_Q(z) = -2z_i^{-2} \sum_{j = 1}^{n}\Omega_{ij} z_{j}^{-1} < 0\ee
		for every $i$ in $\mc V$ and $z$ in $\R_{++}^n$.
	\end{enumerate}
\end{lemma}

\begin{proof} 
	By \eqref{PhiQ-intervention-general}, $\Phi_Q(z) = (z^{-1})' \Omega z^{-1}$, with $\Omega$ positive definite by Assumption \ref{ass:omega}. This implies that $f(w) = w'\Omega w$ is strictly convex in $w$. Since $\Phi_Q(z) = f(z^{-1})$, $z \rightarrow z^{-1}$ is strictly convex and the gradient of $f$ is positive entrywise, 
	we deduce that $\Phi_Q(z)$ is strictly convex, proving item (i). 
	Note that $\lambda_{\min}\|z^{-1}\|^2_2 \leq (z^{-1})'\Omega z^{-1} \leq \lambda_{\max}\|z^{-1}\|^2_2$, where $\lambda_{\min}, \lambda_{\max}$ denote the smallest and the largest eigenvalue of $\Omega$, strictly positive due to the fact that $\Omega$ is positive definite. The left-hand inequality proves (iii) and the right-hand one proves (ii). The differentiability follows since $\Phi_Q(z)$ is the composition of differentiable functions, the expression of the derivative follows from explicit computation, while its sign follows from the fact that $z$ is positive and that $\Omega$ is non-negative entrywise and positive definite by Assumption \ref{ass:omega}, hence in particular it cannot have a row full of zeros. These facts prove item (iv).
	\qed\end{proof}

\subsection{Properties of the robust volatility reduction problem}\label{sec:problem_properties2}
In this section we analyze the properties of the robust volatility reduction problem \eqref{prob:min-max}. 
The next result gathers some important facts about the function $\bar\Phi_Q$ defined in \eqref{eq:Psi} under Assumptions \ref{ass:Q}-\ref{ass:H}.

\begin{lemma}\label{lemma:Psi properties}
	Consider a Schur stable interaction matrix $A$ and a matrix $Q$ satisfying Assumption \ref{ass:Q} and such that Assumption \ref{ass:H} holds true. Then:
	\begin{enumerate}
		\item[(i)] $\bar\Phi_Q(z)=\rho(H[z]^{-2}H')$;
		\item[(ii)] $\bar\Phi_Q(z)$ is a simple eigenvalue of $H[z]^{-2}H'$;
		\item[(iii)] $\bar\Phi_Q(z)$ is strictly convex in $z$;
		\item[(iv)] there exists $b>0$ such that 
		$\bar\Phi_Q(z)\leq b\|z^{-1}\|^2_2$
		for every $z$ in $\R_{++}^n$\,;
		\item[(v)]
		$\lim_{z \to \partial \mathbb{R}^n_{+}} \bar\Phi_Q(z) = +\infty$;
		\item[(vi)] for every $i$ in $\mc V$ and $z$ in $\R_{++}^n$
	$$\frac{\partial}{\partial z_i}\bar\Phi_Q(z)\le -c\,z_i^{-3}\,,\quad c=2\,h^2\,,\quad h=\min_{k,j}H_{kj}>0\,.$$
	\end{enumerate}
\end{lemma}
\begin{proof}
	(i) The result follows from the property that non-zero eigenvalues of the product of two matrices are invariant with respect to the order of the factors. Hence, using $Q = \xi'\xi$ and the definition of $H = \xi M [\eta]^{-1}$
	$$\ba{lll}\rho\l([z]^{-1}[\eta]^{-1}M'QM[\eta]^{-1}[z]^{-1}\r)&=&\rho\l([z]^{-1}H'H[z]^{-1}\r)\\[5pt] &=&\rho\l(H[z]^{-2}H'\r)\,.\ea$$
	
	To address the remaining items, we introduce the function $f:\R^n_+\to\R_+$ given by
	\be\label{f} f(x):=\rho\l(H[x]H'\r)\,.\ee
	Notice that $\bar\Phi_Q(z)=f(z^{-2})$.
	
	We now prove some properties of $f$.
	\begin{enumerate}
		\item For every $y$ in $\R^m$, the function $x\mapsto \|H[x]H'y\|_2$ is the $2$-norm of a linear function of $x$ and thus is convex. Hence, $f$ can be represented as the max of convex functions by $$f(x)=\max\limits_{y\in\R^m:\|y\|_2=1}\|H[x]H'y\|_2$$
		and is therefore convex.
		
		\item $f(x)$ is a simple eigenvalue of $H[x]H'$ for $x \neq \mb 0$. This follows by Perron--Frobenius theorem and from the fact that $H[x]H'$ is irreducible. In particular, the irreducibility follows from the fact that $H$ is entrywise positive by Assumption \ref{ass:H}, hence
		\be\label{eq:irreducible}
		(H[x]H')_{ij} = \sum_{k=1}^n H_{ik} x_k H_{jk} > 0\,, \quad \forall x \neq \mb 0\,.
		\ee
		\item 
		If we put
		$$
		b=\max\limits_{x\,:\, ||x||_1=1}f(x)\,,$$
		homogeneity of $f$ implies that $f(x)=||x||_1f(\frac{x}{||x||_1})$ for $x \neq \mb 0$, yielding
		$f(x)\leq b||x||_1$,
		with $b>0$ due to \eqref{eq:irreducible}.
		\item For every $i,j = 1,\dots,m$ and $k = 1,\dots,n$,
		$$
		x_k \to +\infty \ \implies \ (H[x]H')_{ij} \to +\infty\,.
		$$
		This follows from \eqref{eq:irreducible} and from the fact that $H$ is entrywise positive.
%
%
%
	\end{enumerate}
	
	We notice that item 2) yields item (ii), item 3) yields item (iv), item 4) yields item (v).
	
	We now prove the strict convexity of $\bar\Phi_Q(z)$ (item (iii)).
	Fix $z_1 \neq z_2$ in $\R^n_{++}$ and $\lambda\in (0,1)$. Since the function $x\mapsto x^{-2}$ is strictly convex on $\R_+$, it holds
	\be\label{-1conv}  (\lambda z_1+(1-\lambda)z_2)^{-2} \le \lambda z_1^{-2}+(1-\lambda)z_2^{-2} \ee
	componentwise, with the inequality being strict in at least one component since $z_1 \neq z_2$.
	We now compute as follows
	$$\ba{rcl} \bar\Phi_Q(\lambda z_1+(1-\lambda)z_2) &=& f((\lambda z_1+(1-\lambda) z_2)^{-2})\\ &<& f(\lambda z_1^{-2}+(1-\lambda)z_2^{-2})\\ &\le& \lambda f(z_1^{-2})+(1-\lambda)f(z_2^{-2})\\ &=& \lambda\bar\Phi_Q(z_1)+(1-\lambda)\bar\Phi_Q(z_2)\,,\ea$$
	where in the first inequality we have used \eqref{-1conv} and the strict monotonicity of $f$ with respect to every component (see the proof of Lemma~\ref{lemma:derPsi})) and in the second inequality the convexity of $f$ (item 1) above). This ends the proof.
	
	We finally prove item (vi). By Assumption \ref{ass:H}, $H$ is entrywise
	positive, so that $h=\min_{k,j}H_{kj}>0$. Moreover, for every $z$ in $\R^n_{++}$, the matrix
	$H[z]^{-2}H'$ is entrywise positive. Hence, by the Perron--Frobenius theorem, its dominant
	eigenvector is entrywise positive up to its sign. Since the right-hand side of
	\eqref{Psi derivative} depends on $v(z)$ only through $(H_i'v(z))^2$, we can choose $v(z)>0$
	without loss of generality. Then, for every $i$ in $\mc V$,
	$$
	\begin{aligned}
	H_i'v(z)& =\sum_{k=1}^m H_{ki}\,v_k(z)\ge h\sum_{k=1}^m v_k(z)\\
	& =h\,\|v(z)\|_1\ge h\,\|v(z)\|_2=h\,,
	\end{aligned}
	$$
	where the last inequality follows from $\|x\|_1\ge\|x\|_2$ for every $x$ in $\R^m$, and the
	final equality from $\|v(z)\|_2=1$. Plugging this bound into \eqref{Psi derivative} (Lemma
	\ref{lemma:derPsi}), we get
	$$
	\frac{\partial}{\partial z_i}\bar\Phi_Q(z)=-2\,(H_i'v(z))^2\,z_i^{-3}\le-2\,h^2\,z_i^{-3}\,,
	$$
	which proves item (vi).
	\qed\end{proof}
	
	\begin{proof}\emph{(of Lemma \ref{lemma:derPsi})}
	A standard application of the Implicit function theorem (see Theorem 7.5 in \cite{magnus2019matrix}) yields that $f$ defined in \eqref{f} is of class $\mc C^{\infty}$, together with the corresponding normalized eigenvector $v(x)$. Differentiating the relation $H[x]H'v(x)=f(x)v(x)$ with respect to $x_i$ and then pre-multiplying by the row vector $v'(x)$, we obtain
	$$v'H_iH_i'v+v'H[x]H'\frac{\partial v}{\partial x_i}=\frac{\partial f}{\partial x_i}v'v+fv'\frac{\partial v}{\partial x_i}$$
	This yields
	$\partial f / \partial x_i=(H_i'v(x))^2>0$.
	Strict positivity is a consequence of $H[x]H'$ being irreducible, so that the dominant eigenvector $v(x)$ is strictly positive by Perron--Frobenius theorem, and of the fact that $H_i$ is a column of a strictly positive matrix. This implies the statement. \qed
	\end{proof}

\subsection{Convex optimization and Lagrangian techniques}\label{sec:convex-general}
As established by Lemmas \ref{lemma:volatility-intervention}-\ref{lemma:Psi properties}, under certain assumptions the two optimization problems \eqref{prob:min} and \eqref{prob:min-max} lead us to
\be\label{prob:min-F}\min_{\ds z\in\mathcal Z_{\beta}}F(z)\,,\ee
that is the minimization on the compact convex set $\mathcal Z_{\beta}$ of a differentiable strictly convex function $F:\R_{++}^n\to\R_+$ satisfying
\be\label{coercive}F(z)\leq b\|z^{-1}\|^2_2,\quad \forall z\in\R_{++}^n\ee
for a constant $b>0$, and such that there exists a constant $c>0$ such that \be\label{eq:derivata}\frac{\partial F(z)}{\partial z_i} \le - c z_i^{-3}\,, \quad \forall i \in \mc V, \ \forall z \in \R_{++}^n\,,\ee
\be\label{eq:limit}\lim_{z \to \partial \mathbb{R}^n_{+}} F(z) = +\infty\,.\ee
We define $z^*(\beta)$ to be the unique solution of \eqref{prob:min-F}.

In this section, we make a fundamental study of this class of problems, giving insight on the shape of the solution $z^*(\beta)$ and particularly its dependence on the parameter $\beta$. This analysis will prove instrumental for the proof of Theorem \ref{thm:volatility_robust} and Theorem \ref{thm:volatility}.
It turns out that, as $\beta$ varies, the solution exhibits saturation effects, that is, $z^*_i(\beta)=1$  for some nodes $i$ (corresponding to null intervention).
One of our main results will be to show that, in both cases, $z^*(\beta)$ is non-decreasing in $\beta$ so that the set of nodes on which the intervention is null is non-increasing in $\beta$ and eventually, for $\beta$ above a certain threshold, all nodes will receive a non-null intervention.

As a number of results will be proven for the generic problem on $F:\R_{++}^n\to\R$ on the compact convex set $\mathcal Z_{\beta}$, we now set some general notation.
Given $\beta$, we let $$\mathcal A_{\beta}=\{i \in \mc V\,|\, z^*_i(\beta) > 1\},\quad \mathcal C_{\beta}=\{i \in \mc V\,|\,z^*_i(\beta)=1\}\,,$$
denote the set of active and non-active nodes under the optimal intervention $z^*(\beta)$ as a function of $\beta$.

It will be convenient to define a family of related ``relaxed'' optimization problems.
Given $\mathcal A\subseteq \mc V$, we define $\mathcal Z^{\mathcal A}_{\beta}$ as
\be\label{ZbetaA}\mathcal Z^{\mathcal A}_{\beta}=\{z\in\R_{++}^n\;|\; z_i=1\,\ \forall i\notin\mc A,\; \sum_{i}\alpha_i^2z_i^{2}\le\beta\}\,.\ee
We then consider the auxiliary minimization problems
\be\label{prob:min-aux}\min_{\ds z\in\mathcal Z^{\mathcal A}_{\beta}}F(z)\,.\ee
Problem \eqref{prob:min-aux} differs from the original problem \eqref{prob:min-F} in two aspects: on the one hand, \eqref{prob:min-aux} imposes that nodes in $\mc C^{\mc A} = \mc V \setminus \mc A$ are non-active; on the other hand, for all nodes in $\mc A$ the planner is allowed to set an intervention below $1$.

Note that the domain $\mathcal Z^{\mathcal A}_{\beta}$ is still convex but no longer compact.
However, since when any of the variables $z_i$ approach $0$ the target functional grows unbounded, we have that the minimum exists and is unique: we call it $z^{\mathcal A}(\beta)$. The next result will characterize such solutions and prove that
$z^{\mathcal A_{\beta}}(\beta)=z^*(\beta)$,
namely, the solution $z^{\mc A_\beta}(\beta)$ of \eqref{prob:min-aux} with $\mc A = \mc A_\beta$ and budget $\beta$ coincides with the solution $z^*(\beta)$ of \eqref{prob:min-F}. 

The minimum in \eqref{prob:min-aux} can be characterized as a Lagrangian stationary point.
It is sufficient to introduce the active variables vector $\omega=z_{|\mathcal A}$ and define $F^{\mathcal A}: \R_{++}^{\mc A}\to\R$ by $F^{\mathcal A}(\omega)=F((\omega, \1_{\mc C^{\mc A}}))$, where we assume without loss of generality that the nodes are ordered in such a way that the first nodes belong to $\mc A$ and the last nodes belong to $\mc C^{\mc A}$. 
We also define the constraint function $$G^{\mathcal A}_\beta(\omega) =\sum_{i\in\mc A}\alpha_i^2\omega_i^{2}+\sum_{i\in\mc C^{\mc A}}\alpha_i^2-\beta = \sum_{i\in\mc A}\alpha_i^2\omega_i^{2}+\beta_{\min}^{\mc C^{\mc A}} - \beta$$ and
\be\ba{l}\mathcal W^{\mathcal A}_{\beta}=\{\omega\in\R_{++}^{\mc A}\;|\; G^{\mathcal A}_\beta(\omega)\le 0\},\\[5pt] \partial \mathcal W^{\mathcal A}_{\beta}=\{\omega\in\R_{++}^{\mc A}\;|\; G^{\mathcal A}_\beta(\omega)=0\}\,.\ea\ee
$\mc W_\beta^{\mc A}$ represents the set of feasible protection vectors subject to the budget constraint, provided that $z_i = 1$ for all nodes $i$ in $\mc C^{\mc A}$. Consider now the Lagrangian $\mathcal L^{\mathcal A}:\R_{++}^{\mc A}\times \R_{++} \to\R$ associated with $F^{\mathcal A}$: 
\be\label{eq:lagrangian}\mathcal L^{\mathcal A}(\omega, \lambda)=F^{\mathcal A}(\omega)+\lambda G^{\mathcal A}_\beta(\omega)\,.\ee

\begin{proposition}\label{prop:Lagr} 
Let $\emptyset \neq \mc A\subseteq\mc V$ and assume that $\beta > \beta_{\min}^{\mc C^{\mc A}}=\sum_{i\in\mc C^{\mc A}}\alpha_i^2$.
Then:
\begin{enumerate}
\item[(i)] there exists a function $\omega^{*\mathcal A}: \R_{++} \to\R_{++}^{\mc A}$ such that, for every $\lambda >0$, $\omega^{*\mathcal A}(\lambda)$ is the unique minimizer of $\mathcal L^{\mathcal A}(\omega, \lambda)$ and the unique solution of the equation
$\nabla_{\omega}\mathcal L^{\mathcal A}(\omega, \lambda)=0$;
\item[(ii)] $\omega^{*\mathcal A}$ is continuous and, for every $i$ in $\mc A$, $$\lim\limits_{\lambda \to 0^+}\omega^{*\mathcal A}_i(\lambda)= +\infty,\qquad \lim\limits_{\lambda \to +\infty}\omega^{*\mathcal A}_i(\lambda)= 0 \,;$$
\item[(iii)] there exists a unique $\lambda =\gamma(\beta)$ such that $$G_\beta^{\mathcal A}(\omega^{*\mathcal A}(\gamma(\beta)))=0\,;$$
\item[(iv)] the unique solution of the optimization problem \eqref{prob:min-aux} is
\be\label{eq:zA}
z^{\mc A}(\beta)=(\omega^{*\mathcal A}(\gamma(\beta)), \1_{\mc C^{\mc A}})\,;
\ee
\item[(v)] $z^*(\beta) = z^{\mc A_\beta} (\beta)$ for every $\beta > \beta_{\min}$.
\end{enumerate}
\end{proposition}
	
\begin{proof}
(i) The fact that $\beta > \beta_{\min}^{\mc C^{\mc A}}$ ensures that the set of feasible interventions $\mc W_\beta^{\mc A}$ is non-empty. Since, by assumption, $F^{\mathcal A}$ is strictly convex, $\mathcal L^{\mathcal A}(\omega,\lambda)$ is strictly convex in $\omega$ for every $\lambda> 0$. 
Since, as $F^{\mc A}$, $\mathcal L^{\mathcal A}(\omega,\lambda)$ grows unbounded when any of the components of $\omega$ approach the value $0$, and since, as $G^\mc A_\beta$, $\mathcal L^{\mathcal A}(\omega,\lambda)$ grows unbounded when any of the components of $\omega$ grows unbounded, $\mathcal L^{\mathcal A}(\omega,\lambda)$ has a unique minimum for $\omega\in\R_{++}^{\mc A}$ for every $\lambda >0$.
This yields the existence of a function $\omega^{*\mathcal A}:\R_{++}\to \R_{++}^{\mc A}$ such that $\omega^{*\mathcal A}(\lambda)$ is the unique minimum point of $\mathcal L^{\mathcal A}$ and satisfies $$\nabla_{\omega}\mathcal L^{\mathcal A}(\omega^{*\mathcal A}(\lambda), \lambda)=0\,.$$

(ii) Note that
$$F^{\mc A}(\omega^{*\mc A}(\lambda))+\lambda G_\beta^{\mc A}(\omega^{*\mathcal A}(\lambda)) = \mathcal L^{\mathcal A}(\omega^{*\mathcal A}(\lambda),\lambda)\,,$$
$$\begin{aligned}
\mathcal L^{\mathcal A}(\omega^{*\mathcal A}(\lambda),\lambda) & = \min\limits_{\omega\in \R^{\mc A}_{++}} \mc L^{\mc A}(\omega,\lambda) \le \min\limits_{\omega\in \partial \mathcal W^{\mathcal A}_{\beta}} \mc L^{\mathcal A}(\omega,\lambda) \\
& = \min\limits_{\omega\in \partial \mathcal W^{\mathcal A}_{\beta}} F^{\mathcal A}(\omega)=:\kappa\,,\end{aligned}$$
where 
$\kappa$ is finite and independent of $\lambda$, since $\partial\mc W^{\mc A}_\beta$ is non-empty because $\mc A\neq\emptyset$ and $\beta>\beta^{\mc C^{\mc A}}_{\min}$.
Using $F^{\mc A}\ge0$ and the definition of $G^{\mc A}_\beta$, this inequality yields
$$
\sum_{i\in\mc A}\alpha_i^2\big(\omega_i^{*\mc A}(\lambda)\big)^2\le\frac{\kappa}{\lambda}+\beta-\beta^{\mc C^{\mc A}}_{\min}\,,
$$
$$
F^{\mc A}(\omega^{*\mc A}(\lambda))\le\kappa+\lambda\big(\beta-\beta^{\mc C^{\mc A}}_{\min}\big)\,.
$$
Hence, for every $0<\lambda_-<\lambda_+$, the first inequality implies that $\omega^{*\mathcal A}(\lambda)$ is bounded for $\lambda\in[\lambda_-,\lambda_+]$, while the second one, together with \eqref{eq:limit}, implies that $\omega^{*\mathcal A}(\lambda)$ is also bounded away from the boundary $\partial \R_{+}^{\mc A}$ for $\lambda\in[\lambda_-,\lambda_+]$.
We now prove continuity.
Let $\lambda_n$ be a sequence in $\R_{++}$ such that $\lambda_n\to\tilde\lambda\in \R_{++}$, so that $\lambda_n\in[\lambda_-,\lambda_+]$ for every $n$, for some $0<\lambda_-<\lambda_+$.
Previous considerations imply that, up to passing to a subsequence, we can assume that $\omega^{*\mathcal A}(\lambda_n)\to\tilde\omega$ when $n\to +\infty$ for some $\tilde\omega$ in $\R_{++}^{\mc A}$. We now want to prove that $\tilde \omega = \omega^{*\mc A}(\tilde \lambda)$.
Continuity of $\mathcal L^{\mathcal A}$ implies that $\mathcal L^{ \mathcal A}(\omega^{*\mathcal A}(\lambda_n),\lambda_n)\to \mathcal L^{ \mathcal A}(\tilde\omega, \tilde\lambda)$.
If, by contradiction, $\tilde\omega\neq \omega^{*\mathcal A}(\tilde\lambda)$ we would have that $\mathcal L^{ \mathcal A}(\tilde\omega, \tilde\lambda)>\mathcal L^{ \mathcal A}(\omega^{*\mathcal A}(\tilde\lambda), \tilde\lambda)$.
By continuity, if $ n$ is sufficiently large, we also have $\mathcal L^{ \mathcal A}(\omega^{*\mathcal A}(\lambda_{n}), \lambda_n)>\mathcal L^{ \mathcal A}(\omega^{*\mathcal A}(\tilde\lambda), \lambda_n)$, contradicting the optimality of $\omega^{*\mathcal A}(\lambda_{n})$.
Since this argument applies to every subsequence of $\omega^{*\mc A}(\lambda_n)$, every subsequence admits a further subsequence converging to $\omega^{*\mc A}(\tilde\lambda)$, so that the whole sequence $\omega^{*\mc A}(\lambda_n)$ converges to $\omega^{*\mc A}(\tilde\lambda)$, which proves continuity.

We now prove the first limit relation in (ii). By item (i),
$\nabla_\omega\mc L^{\mc A}(\omega^{*\mc A}(\lambda),\lambda)=0$, i.e., for every $i \in \mc A$,
$$
2\lambda\alpha_i^2\,\omega^{*\mc A}_i(\lambda)
=-\frac{\partial F}{\partial z_i}\bigl((\omega^{*\mc A}(\lambda),\1_{\mc C^{\mc A}})\bigr)
\ge c\,\bigl(\omega^{*\mc A}_i(\lambda)\bigr)^{-3}\,,
$$
where the inequality follows from \eqref{eq:derivata}. Hence,
$$
\omega^{*\mc A}_i(\lambda)\ge\Bigl(\frac{c}{2\alpha_i^2\lambda}\Bigr)^{\frac14}
\stackrel{\lambda\to0^+}{\longrightarrow}+\infty\,.
$$
To prove the second limit relation in (ii), note that, for $\lambda \ge 1$,
\be\label{eq:prop1_F}
\begin{aligned}
F^{\mc A}(\lambda^{-\frac 14}\1_{\mc A}) & = F(\lambda^{-\frac 14}\1_{\mc A},\1_{\mc C^{\mc A}}) \le F(\lambda^{-\frac 14}\1_{\mc V}) \\
& \le b \|(\lambda^{-\frac 14}\1_{\mc V})^{-1}\|^2_2 = nb \lambda^{\frac 12}\,,
\end{aligned}
\ee
where the first inequality follows from the monotonicity of $F$ and the second one from \eqref{coercive}. Observe now that
	\be\label{eq:prop1_1}
	\begin{aligned}
		\lambda G_\beta^{\mc A}(\omega^{*\mc A}(\lambda)) & \le \lambda G_\beta^{\mc A}(\omega^{*\mc A}(\lambda)) + F^{\mc A}(\omega^{*\mc A}(\lambda)) \\
		& = \mc L^{\mc A}(\omega^{*\mc A}(\lambda),\lambda) \le \mc L^{\mc A}(\lambda^{-\frac 14}\1_{\mc A},\lambda) \\
		& = F^{\mc A}(\lambda^{-\frac 14}\1_{\mc A}) + \lambda G^{\mc A}_\beta(\lambda^{-\frac 14}\1_{\mc A})\,.
	\end{aligned}
	\ee
	Moreover,
	$$
	\lambda G_\beta^{\mc A}(\lambda^{-\frac 14}\1_{\mc A}) = \lambda^{\frac 12} \sum_{i \in \mc A} \alpha_i^2 + \lambda(\beta_{\min}^{\mc C^{\mc A}}-\beta)\,,
	$$
	$$
	\lambda G_\beta^{\mc A}(\omega^{*\mc A}(\lambda)) = \lambda\sum_{i\in\mc A}\alpha_i^2(\omega^{*\mathcal A}_i(\lambda))^2+\lambda(\beta_{\min}^{\mc C^{\mc A}}-\beta)\,.
	$$
Plugging the latter two equations and \eqref{eq:prop1_F} into \eqref{eq:prop1_1}, we get
$$
\begin{aligned}
\sum_{i\in\mc A}\alpha_i^2(\omega^{*\mathcal A}_i(\lambda))^2 & \le \lambda^{-\frac 12} \sum_{i \in \mc A} \alpha_i^2 + \lambda^{-1}F^{\mc A}(\lambda^{-\frac 14}\1) \\
& \le \lambda^{-\frac 12} \big(\sum_{i \in \mc A} \alpha_i^2 + nb \big) \stackrel{\lambda\to+\infty}{\longrightarrow} 0 \,.
\end{aligned}
$$
This proves the second limit relation.

(iii)-(iv) By item (ii), the function $G_\beta^{\mc A}(\omega^{*\mathcal A}(\lambda))$ is continuous in $\lambda$ and
satisfies 
$$\lim\limits_{\lambda \to 0^+}G_\beta^{\mc A}(\omega^{*\mathcal A}(\lambda))= +\infty\,,$$
$$\lim\limits_{\lambda \to +\infty}G_\beta^{\mc A}(\omega^{*\mathcal A}(\lambda))=\beta_{\min}^{\mc C^{\mc A}} - \beta < 0\,.$$
This yields existence in (iii).
We now prove item (iv) and uniqueness in (iii). Let $\lambda>0$ be such that $G^{\mc A}_\beta(\omega^{*\mc A}(\lambda))=0$, so that $\omega^{*\mc A}(\lambda)\in\mc W^{\mc A}_\beta$. For every $\omega$ in $\mc W^{\mc A}_\beta$, we have $G^{\mc A}_\beta(\omega)\le0$, and hence
$$
\begin{aligned}
F^{\mc A}(\omega)& \ge F^{\mc A}(\omega)+\lambda G^{\mc A}_\beta(\omega)=\mc L^{\mc A}(\omega,\lambda)\\
&\ge\mc L^{\mc A}(\omega^{*\mc A}(\lambda),\lambda)=F^{\mc A}(\omega^{*\mc A}(\lambda))\,.
\end{aligned}
$$
Hence, $\omega^{*\mc A}(\lambda)$ is a minimizer of $F^{\mc A}$ over $\mc W^{\mc A}_\beta$. Since $F^{\mc A}$ is strictly convex and $\mc W^{\mc A}_\beta$ is convex, such a minimizer is unique. Through the identification of $\mc W^{\mc A}_\beta$ with $\mc Z^{\mc A}_\beta$ given by $\omega\mapsto(\omega,\1_{\mc C^{\mc A}})$, this proves item (iv).
Assume now by contradiction that there exist $\lambda_1\neq\lambda_2$ such that $G^{\mc A}_\beta(\omega^{*\mc A}(\lambda_1))=G^{\mc A}_\beta(\omega^{*\mc A}(\lambda_2))=0$. By the argument above, $\omega^{*\mc A}(\lambda_1)$ and $\omega^{*\mc A}(\lambda_2)$ are both the unique minimizer of $F^{\mc A}$ over $\mc W^{\mc A}_\beta$, so that $\omega^{*\mc A}(\lambda_1)=\omega^{*\mc A}(\lambda_2)=:\tilde\omega$. Subtracting the stationarity conditions $\nabla_\omega\mc L^{\mc A}(\tilde\omega,\lambda_1)=0$ and $\nabla_\omega\mc L^{\mc A}(\tilde\omega,\lambda_2)=0$, we get
$$
(\lambda_1-\lambda_2)\nabla G^{\mc A}_\beta(\tilde\omega)=2(\lambda_1-\lambda_2)[\alpha^{\mc A}]^2\tilde\omega=\mathbf 0\,,
$$
which is impossible since $[\alpha^{\mc A}]^2\tilde\omega$ is a positive vector. This proves uniqueness in (iii).

(v) Fix $\beta>\beta_{\min}$, let $\mathcal A=\mathcal A_\beta$ and
$\mathcal C=\mathcal C_\beta=\mathcal V\setminus\mathcal A$. Note that $\mc A\neq\emptyset$, since otherwise $z^*(\beta)=\1$, the budget constraint would not be active, and, by \eqref{eq:derivata}, increasing any component of $z^*(\beta)$ would decrease $F$, contradicting optimality. Hence, items (i)--(iv) apply to $\mc A$.
We first show that $z^*(\beta)$ is a minimizer of~\eqref{prob:min-aux}. By definition of
$\mathcal A_\beta$, we have that $z^*_i(\beta)=1$ for every $i\in\mathcal C$, so that
$z^*(\beta)\in\mathcal Z^{\mathcal A}_\beta$. Assume by contradiction that there exists
$\hat z\in\mathcal Z^{\mathcal A}_\beta$ such that $F(\hat z)<F(z^*(\beta))$, and, for
$t\in(0,1]$, let $z_t=(1-t)\,z^*(\beta)+t\,\hat z$.
Since $\mathcal Z^{\mathcal A}_\beta$ is convex, $z_t\in\mathcal Z^{\mathcal A}_\beta$ for
every $t\in(0,1]$, i.e., $(z_{t})_i=1$ for every $i\in\mathcal C$ and
$\sum_{i}\alpha_i^2(z_t^2)_i\le\beta$. Moreover, since $z^*_i(\beta)>1$ for every
$i\in\mathcal A$ and $\mathcal A$ is finite, there exists $\bar t\in(0,1]$ such that
$(z_t)_i>1$ for every $i\in\mathcal A$ and $t\in(0,\bar t\,]$. Hence, $z_t\ge\1$, so
that $z_t\in\mathcal Z_\beta$ for every $t\in(0,\bar t\,]$. On the other hand, by convexity
of $F$,
$$
F(z_t)\le(1-t)F(z^*(\beta))+tF(\hat z)<F(z^*(\beta))\,,\quad t\in(0,\bar t\,]\,,
$$
which contradicts the optimality of $z^*(\beta)$ for~\eqref{prob:min-F}. Therefore, $z^*(\beta)$
is a minimizer of $F$ over $\mathcal Z^{\mathcal A}_\beta$. Since, by item (iv), the
optimization problem~\eqref{prob:min-aux} admits the unique solution $z^{\mathcal A}(\beta)$, we
conclude that $z^*(\beta)=z^{\mathcal A_\beta}(\beta)$. \hfill
\qed\end{proof}

As will be proved in the next two sections, a crucial property valid in both cases under study, i.e., $F=\Phi_Q$ or $F=\bar\Phi_Q$, is that, for every choice of $\mc A\subseteq \mc V$, the minimizer $z^{\mc A}(\beta)$ is non-decreasing in $\beta$, componentwise. We now show that, if the solution $z^{\mc A}(\beta)$ for a fixed set of active nodes $\mc A$ is monotone, the monotonicity is inherited by the solution of the original optimization problem over $\mc Z_{\beta}$. Furthermore, $z^*(\beta)$ is continuous.
\begin{proposition}\label{prp:technical} Assume that, for every choice of $\mc A\subseteq \mc V$, the minimizer $z^{\mc A}(\beta)$ is non-decreasing in $\beta$ componentwise.
Then, the function $z^*(\beta)$ is continuous and non-decreasing in $\beta$, componentwise.
\end{proposition}
\begin{proof}
We start with continuity.
Fix $\beta\ge\beta_{\min}$ and consider a sequence $\beta_k\to\beta$ (with $\beta_k\ge\beta_{\min}$). Since $z^*(\beta_k)$ belongs to a compact set for $\beta_k$ in a bounded interval, it is sufficient to show that, for every sequence $\beta_k\to\beta$ such that $z^*(\beta_k)\to\bar z$, we have $\bar z=z^*(\beta)$. Note that $\bar z\in\mc Z_\beta$, since the constraints defining $\mc Z_{\beta_k}$ are closed and $\beta_k\to\beta$.
Consider now any sequence $\bar z_k\in\mc Z_{\beta_k}$ such that $\bar z_k\to z^*(\beta)$ for $k\to +\infty$.
Since $F(z)$ is continuous, we have that $F(z^*(\beta_k))\to F(\bar z)$ and $F(\bar z_k)\to F (z^*(\beta))$.
Since $\bar z_k \in \mc Z_{\beta_k}$, it follows that $F (z^*(\beta_k))\le F (\bar z_k)$ for every $k$. Hence, taking the limit as $k\to+\infty$, we get $F (\bar z)\le F (z^*(\beta))$ and thus $F (\bar z)=F (z^*(\beta))$, since $z^*(\beta)$ is the optimum. 
Since $F (z)$ is strictly convex, it follows that $\bar z=z^*(\beta)$. 
This proves continuity.

We now prove monotonicity. We first show that, for every $\bar\beta\ge\beta_{\min}$, there
exists $\delta>0$ such that $\mathcal A_\beta$ is constant on $(\bar\beta,\bar\beta+\delta)$
and, if $\bar\beta>\beta_{\min}$, on $(\bar\beta-\delta,\bar\beta)$. We consider the right
neighborhood, the left one being analogous. Let
$s=\limsup_{\beta\downarrow\bar\beta}|\mathcal A_\beta|$ and let $\delta>0$ be such that
$|\mathcal A_\beta|\le s$ for every $\beta\in(\bar\beta,\bar\beta+\delta)$. Fix
$\beta_1\in(\bar\beta,\bar\beta+\delta)$ with $|\mathcal A_{\beta_1}|=s$, let
$\mathcal A=\mathcal A_{\beta_1}$, and consider the set
$E=\{\beta\in[\beta_1,\bar\beta+\delta):\mathcal A_\beta=\mathcal A\}$, which contains $\beta_1$.
The set $E$ is open in $[\beta_1,\bar\beta+\delta)$: if $\beta\in E$, by continuity of
$z^*$ we have $\mathcal A\subseteq\mathcal A_{\beta'}$ for $\beta'$ close to $\beta$, and
$|\mathcal A_{\beta'}|\le s=|\mathcal A|$ yields $\mathcal A_{\beta'}=\mathcal A$.
The set $E$ is also closed in $[\beta_1,\bar\beta+\delta)$: if $E\ni\beta_k\to\beta$, then
$z^*(\beta_k)=z^{\mathcal A}(\beta_k)$ by Proposition~\ref{prop:Lagr}(v), so that, by the
monotonicity of $z^{\mathcal A}$, $z^*_i(\beta_k)\ge z^*_i(\beta_1)>1$ for every
$i\in\mathcal A$; by continuity, $z^*_i(\beta)>1$ for every $i\in\mathcal A$, i.e.,
$\mathcal A\subseteq\mathcal A_\beta$, and hence $\mathcal A_\beta=\mathcal A$ as before.
By connectedness, $E=[\beta_1,\bar\beta+\delta)$. Since $\beta_1$ can be chosen arbitrarily
close to $\bar\beta$, $\mathcal A_\beta$ is constant on $(\bar\beta,\bar\beta+\delta)$.

It follows that, on each of the intervals $(\bar\beta-\delta,\bar\beta)$ and
$(\bar\beta,\bar\beta+\delta)$, $z^*(\beta)=z^{\mathcal A}(\beta)$ for some fixed
$\mathcal A$, so that $z^*$ is non-decreasing there and, by continuity, on
$[\bar\beta-\delta,\bar\beta+\delta]$. Hence, $z^*$ is locally non-decreasing at every point
and, by a standard compactness argument, non-decreasing on $[\beta_{\min},+\infty)$. \qed

\end{proof}

Using the above result, we can give a complete description of the optimal solution $z^*(\beta)$ of \eqref{prob:min-F}. 
This is the content of the following result that follows directly from Proposition \ref{prp:technical}.
\begin{corollary}\label{corol:final}
Assume that, for every choice of $\mc A\subseteq \mc V$, the minimizer $z^{\mc A}(\beta)$ is non-decreasing in $\beta$, componentwise.
Then, there exists a finite sequence of points
$$\beta^0>\beta^1>\dots>\beta^s=\beta_{\min}$$
and subsets $\mc V\supsetneq\mc A^{0}\supsetneq \mc A^1\supsetneq\dots\supsetneq\mc A^{s-1}$ such that
$$\mc A_{\beta}=\l\{\ba{ll}
\mc V\quad &\hbox{if}\; \beta>\beta^0\\ 
\mc A^k\; &\hbox{if}\; \beta^{k+1}<\beta\le\beta^{k},\; k=0,\dots,s-1 \ea\,,\r.$$
$$z^*(\beta)=\l\{\ba{ll}
z^{\mc V}(\beta)\quad &\hbox{if}\; \beta>\beta^0\\ 
z^{\mc A^k}(\beta)\; &\hbox{if}\; \beta^{k+1}<\beta\le\beta^{k},\; k=0,\dots ,s-1.\ea\r.$$
\end{corollary}
\begin{proof}
We first show that
\be\label{eq:limit_z}
\lim_{\beta \to +\infty} \gamma(\beta) = 0\,.
\ee
To prove this, observe that, by Proposition \ref{prop:Lagr}(iii) and by definition of $G_\beta^{\mc V}$, there must exist a node $i$ in $\mc V$ such that 
\be\label{eq:limit_omega}
\lim_{\beta \to + \infty}
\omega_i^{*\mc V}(\gamma(\beta)) = +\infty\,.
\ee
Since $\omega^{*\mc V}(\lambda)$ is continuous by Proposition \ref{prop:Lagr}(ii), this implies \eqref{eq:limit_z}, which yields by Proposition \ref{prop:Lagr}(ii) that \eqref{eq:limit_omega} holds true for every $i$ in $\mc V$. Hence, for sufficiently large $\beta$, the solution $z^{\mc V}(\beta) = \omega^{*\mc V}(\gamma(\beta))$ of \eqref{prob:min-aux} with $\mc A = \mc V$ is above $1$ in every component and is therefore feasible for the original minimization problem \eqref{prob:min-F}, since it belongs to $\mc Z_\beta$. Hence, because of the strict convexity of the problem, $\mc A_\beta = \mc V$ and $z^*(\beta) = z^{\mc V}(\beta)$ by Proposition \ref{prop:Lagr}(v) for sufficiently large $\beta$. 

The existence of a sequence of points $\beta^k$ where at least an active node becomes inactive follows immediately from the fact that $z^*(\beta_{\min}) = \1$ and from the monotonicity of the optimal solution $z^*(\beta)$, which follows from the assumption that $z^{\mc A}(\beta)$ is monotone for every subset $\mc A \subseteq \mc V$ and from Proposition \ref{prp:technical}.\qed
\end{proof}

The optimal protection vector $z^*(\beta)$ has the following structure.
Above the threshold $\beta^0$, $z^*(\beta)$ coincides with the solution of problem \eqref{prob:min-aux} with $\mc A = \mc V$. 
At $\beta=\beta^0$ one or more components saturate at their lower bound $1$ and for an interval of values $(\beta^1, \beta^0]$ all remaining components remain strictly above the corresponding lower bound and the optimum $z^*(\beta)$ coincides with the solution of problem \eqref{prob:min-aux} with $\mc A=\mc A_{\beta^0}$.
At $\beta = \beta ^1$ more components will saturate and will remain stable in an interval $(\beta^2,\beta^1]$, and so on, until all components are saturated at $\beta_{\min}$.

\subsection{Proof of Theorem \ref{thm:volatility}}\label{sec:monotonicity1}
This section is devoted to the proof of Theorem \ref{thm:volatility}.
We start by proving Lemma \ref{lemma:bar_omega}, which is instrumental for the proof of the theorem.

\begin{proof}\emph{(of Lemma \ref{lemma:bar_omega}).}
Proposition \ref{prop:Lagr}(i) implies that the Lagrangian function $\mc L^{\mc V}(\omega,\lambda)$ \eqref{eq:lagrangian} with $F = \Phi_Q$ is strictly convex and admits a unique minimum point $\omega^{\mc V}(\lambda)$ in $\R_{++}^{\mc V}$ for every $\lambda>0$. We now note that $\hat\omega$ satisfies \eqref{eq:bar_omega} if and only if it is a minimum point of $\mc L^{\mc V}(\omega,1)$, hence $\hat\omega = \omega^{\mc V}(1)$. Since $\omega^{\mc V}(1)$ is positive and unique, the statement is proved.
\qed
\end{proof}


\begin{proof}\emph{(of Theorem \ref{thm:volatility}).}
Existence and uniqueness of the optimal protection vector $z^*(\beta)$ follow from the strict convexity of $\Phi_Q$ (Lemma \ref{lemma:volatility-intervention}(i)) and from compactness and convexity of the domain $\mc Z_\beta$.
By Lemma \ref{lemma:volatility-intervention}, $\Phi_Q$ is strictly convex and satisfies \eqref{coercive}-\eqref{eq:limit} (in particular, since $\Omega$ is entrywise non-negative, it follows from Lemma
\ref{lemma:volatility-intervention}(iv) that
$\partial\Phi_Q(z) / \partial z_i \le-2\,\Omega_{ii}\,z_i^{-3}$, so that \eqref{eq:derivata}
is satisfied with $c=2\min_{i}\Omega_{ii}>0$), hence the results of Section \ref{sec:convex-general} apply.
We now analyze the shape of the optimal solution $z^{\mc A}(\beta)$ for an arbitrary $\mc A \subseteq \mc V$ and prove its monotonicity in $\beta$, in order to apply Proposition \ref{prp:technical} and Corollary \ref{corol:final}. 
To this end, we analyze further the minimum $\omega^{*\mathcal A}(\lambda)$ of the Lagrangian $ \mc L^{\mathcal A}(\omega, \lambda)$. We set $\mc C = \mc V \setminus \mc A$, so that the target function may be represented by $$\Phi_Q^{\mc A}(\omega) = (\omega^{-1})'\Omega_{\mc A \times \mc A} (\omega^{-1})+2(\omega^{-1})'\Omega_{\mc A \times \mc C} \1+\1'\Omega_{\mc C \times \mc C}\1\,$$
It follows from Proposition \ref{prop:Lagr}(iii)-(iv) that $z^{\mc A}(\beta) = (\omega^{*\mc A}(\lambda),\1_{\mc C})$ for the unique $\lambda = \gamma(\beta) > 0$ such that $G_\beta^{\mc A}(\omega^{*\mc A}(\lambda)) = 0$. From Proposition \ref{prop:Lagr}(i), $\omega^{*\mathcal A}(\lambda)$ satisfies the stationarity condition 
\be\label{stat-eq} \nabla_\omega\mc L^{\mc A}(\omega^{*\mathcal A}(\lambda),\lambda)=0\,.\ee
For compactness of notation, we set $\omega^*(\lambda)=\omega^{*\mathcal A}(\lambda)$, $U=\Omega_{\mc A\times\mc A}$ and $T=\Omega_{\mc{A}\times\mc C}$. We now compute the gradient of the Lagrangian as follows:
\be\label{grad-lag}\nabla_\omega\mc L^{\mc A}(\omega,\lambda)=-2[\omega]^{-2}\l(U\omega^{-1}+T\1\r)+2\lambda [\alpha^{\mc A}]^2\omega.\ee
From \eqref{stat-eq} and \eqref{grad-lag}, we obtain the implicit representation of $\omega^*(\lambda)$
\be\label{stat-eq3} \lambda [\alpha^{\mc A}]^2\omega^*(\lambda) = [\omega^*(\lambda)]^{-2}\l(U(\omega^*(\lambda))^{-1}+T\1_{\mc C}\r)\,,\ee
where $\lambda = \gamma(\beta)$ is derived by imposing $G_\beta^{\mc A}(\omega^*(\lambda)) = 0$, hence in particular
$
\beta = \beta_{\min}^{\mc C} + \sum_{i\in\mc A}\alpha_i^2(\omega_i^*(\lambda))^{2}
$.
This equation and \eqref{stat-eq3} show that $\beta = \hat\zeta(\lambda)$, hence $\hat\zeta$ is invertible with $\hat\zeta^{-1} = \gamma$.
Moreover, if $\mc A = \mc A_\beta$ is the optimal set of active nodes, then $z^*(\beta) = z^{\mc A}(\beta)$ by Proposition \ref{prop:Lagr}(v).

We now aim to characterize $\de \omega^*(\lambda)/ \de \lambda$.
Let $\mc H(\omega,\lambda)$ in $\R^{\mc A\times\mc A}$ denote the Hessian of $\mc L^{\mc A}(\omega,\lambda)$ with respect to $\omega$, with entries $\mc (H(\omega,\lambda))_{ij}=\partial_{\omega_i}\partial_{\omega_j}\mc L^{\mc A}(\omega,\lambda)$.
Differentiating the identity \eqref{stat-eq} with respect to $\lambda$, we obtain
\be\label{stat-eq2}\begin{aligned}
	0 &=\frac{\de}{\de\lambda}\nabla_\omega\mc L^{\mc A}(\omega^*(\lambda),\lambda)\\ 
	&=\mc H(\omega^*(\lambda),\lambda)\frac{\de}{\de\lambda}\omega^*(\lambda)+\frac{\partial}{\partial\lambda}\nabla_\omega\mc L^{\mc A}(\omega^*(\lambda),\lambda)\,.\end{aligned}\ee 
Since the Hessian matrix reads
\be\label{Hessian}\begin{aligned}\mc H(\omega,\lambda)& =  2[\omega]^{-2}U[\omega]^{-2} +2\lambda[\alpha^{\mc A}]^2 + \\
	& + 4[[\omega]^{-3}(U\omega^{-1}+T\1)]\,,\end{aligned}\ee
plugging \eqref{stat-eq3} into \eqref{Hessian} we obtain 
\be\label{Hessian-stat} \mc H(\omega^*(\lambda),\lambda)=2[\omega^*(\lambda)]^{-2}U[\omega^*(\lambda)]^{-2} 
+6\lambda[\alpha^{\mc A}]^2\,.\ee
Differentiating \eqref{grad-lag} and evaluating it in $(\omega^*(\lambda),\lambda)$, we get
\be\label{eq:gradientL} \frac{\partial}{\partial\lambda}\nabla_\omega\mc L^{\mc A}(\omega^*(\lambda),\lambda)=2 [\alpha^{\mc A}]^2\omega^*(\lambda)\,.\ee
Note that $U$ is positive definite by Assumption \ref{ass:omega}. Hence, the Hessian matrix $\mc H(\omega^*(\lambda),\lambda)$ is the sum of two positive definite matrices and therefore it is positive definite and in particular invertible.
We can then invert \eqref{stat-eq2} and obtain
$$\begin{aligned} \frac{\de}{\de \lambda}\omega^*(\lambda)=&-(\mc H(\omega^*,\lambda))^{-1} \frac{\partial}{\partial\lambda}\nabla_\omega\mc L^{\mc A}(\omega^*,\lambda)\\[3pt]
	=&-([\omega^*]^{-2}U[\omega^*]^{-2}+3\lambda[\alpha^{\mc A}]^2)^{-1}[\alpha^{\mc A}]^2\omega^*\,,\end{aligned}$$
where the second equivalence follows from \eqref{Hessian-stat} and \eqref{eq:gradientL}. Using the definition of $\hat U^{\mc A}_\lambda$ given in \eqref{eq:barU}, this expression reads
\be\label{deriv-stat2}\frac{\de}{\de\lambda}\omega^*(\lambda)=-(3\lambda)^{-1} \big(I+\bar U^{\mc A}_\lambda\omega^*(\lambda)\big)^{-1}\omega^*(\lambda)\,,\ee
proving the equality in \eqref{eq:derivative_wthm}.

We now have to prove that such derivative is negative. To this end, we show that $\bar U_\lambda^{\mc A}(\omega^*(\lambda))$ is Schur stable, so that $(I+\bar U_\lambda^{\mc A}(\omega^*(\lambda)))^{-1}$ in \eqref{deriv-stat2} can be expressed as a geometric sum. For compactness of notation, we shall use from now on the symbol $\bar U$ to refer to $\bar U^{\mc A}_\lambda(\omega^*(\lambda))$. Then,
$$\begin{aligned} \bar{U}\omega^*(\lambda) &= (3\lambda)^{-1}[\alpha^{\mc A}]^{-2}[\omega^*(\lambda)]^{-2}U(\omega^*(\lambda))^{-1}\\
	&=(3\lambda)^{-1}[\alpha^{\mc A}]^{-2}\l(\lambda[\alpha^{\mc A}]^2\omega^*(\lambda)-[\omega^*(\lambda)]^{-2}T\1\r)\\
	&\le(3\lambda)^{-1}[\alpha^{\mc A}]^{-2}\l(\lambda[\alpha^{\mc A}]^2\omega^*(\lambda)\r)\\
	&\le 3^{-1}\omega^*(\lambda)\,,\end{aligned}$$
where the second equality comes from \eqref{stat-eq3} and the first inequality from the fact that $T$ is entrywise non-negative by Assumption \ref{ass:omega}.
Since $\omega^*(\lambda)$ has all components strictly positive, it follows from standard results of Perron--Frobenius theory \cite[Corollary 8.1.29]{horn2012matrix} that $\rho(\bar U)\leq 1/3$. Note that, for every $k \ge 0$,
$$\begin{aligned} 
	& \ (\bar{U}^{k}-\bar{U}^{k+1})\omega^*(\lambda) = \bar{U}^k \big(\omega^*(\lambda)-\bar{U}\omega^*(\lambda)\big)\\[2pt]
	= & \ \bar{U}^k \big(\omega^*(\lambda)-(3\lambda)^{-1}[\alpha^{\mc A}]^{-2} [\omega^*(\lambda)]^{-2} U [\omega^*(\lambda)]^{-2} \omega^*(\lambda)\big)\\[2pt]
	= & \ \bar{U}^k \big(\omega^*(\lambda)-(3\lambda)^{-1}[\alpha^{\mc A}]^{-2} (\lambda[\alpha^{\mc A}]^2\omega^*(\lambda)-[\omega^*(\lambda)]^{-2}T\1)\big)\\[2pt]
	= & \ \bar{U}^k \Big(\frac 23 \omega^*(\lambda) + (3 \lambda)^{-1} [\alpha^{\mc A}]^{-2}[\omega^*(\lambda)]^{-2}T\1\Big) \\
	\ge & \ \frac 23 \bar U^k \omega^*(\lambda) >\mb 0\,,
\end{aligned}$$
where the second equality follows from the definition of $\bar U$, the third one from \eqref{stat-eq3} and the first inequality from the fact that $T$ and $\bar U$ are entrywise non-negative by Assumption \ref{ass:omega}. The last inequality follows from the fact that $\omega^* > \mb 0$ and from the fact that $\bar U$ is entrywise non-negative and has positive diagonal elements, since $\Omega_{ii}>0$ for every $i$.
Since $$(I+\bar U)^{-1}\omega^*(\lambda)=\sum_{k \, \hbox{\footnotesize even}}(\bar{U}^{k}-\bar{U}^{k+1})\omega^*(\lambda)>0\,,$$
it follows from \eqref{deriv-stat2} that
$\de\omega^*(\lambda)/\de \lambda<0$.
 The proof of item (iv) is concluded by noticing that $\hat\zeta (\lambda)$ is decreasing since $\omega^*(\lambda)$ is decreasing.

We now prove the monotonicity of $z^{\mc A}(\beta)$ in order to apply Proposition \ref{prp:technical} and Corollary \ref{corol:final}. To this end, note that the composite function $\omega^{*\mathcal A}(\hat\zeta^{-1}(\beta))$ is strictly increasing, componentwise, as it is the composition of two decreasing functions. Therefore, $z^{\mc A}(\beta) = (\omega^{*\mc A}(\hat\zeta^{-1}(\beta)),\1_{\mc C})$ is non-decreasing componentwise. 

The continuity and monotonicity of the solution (item (ii) of the theorem) are proved by the monotonicity of $z^{\mc A}(\beta)$ and Proposition \ref{prp:technical}. Item (iii) is proved by Corollary \ref{corol:final}. 

We are left with proving item (i). Proposition \ref{prop:Lagr}(iii)-(iv)-(v) implies that, for every $\beta$ such that $\mc A_\beta = \mc V$,
$z^*(\beta) = z^{\mc V}(\beta) = \omega^{*\mc V}(\lambda)$
for the unique $\lambda = \gamma(\beta) >0$ such that $G_\beta^{\mc V}(\omega^{*\mc V}(\lambda))=0$. We now aim to find $\omega^{*\mc V}(\lambda)$ and the set of $\beta$ such that $\mc A_\beta = \mc V$. To this end, we use Proposition \ref{prop:Lagr}(i) and find the unique stationary point of the Lagrangian function $\mc L^{\mc V}(\omega,\lambda)$ defined in \eqref{eq:lagrangian} with $F = \Phi_Q$.
The gradient of the Lagrangian is
\be\label{stat}\nabla_\omega \mc L^{\mc V}(\omega,\lambda)=-2[\omega]^{-2}\Omega\omega^{-1}+2\lambda [\alpha]^2\omega\,.\ee
We first show that the minimizer of the Lagrangian has the shape \be\label{eq:omegaV}
\omega^{*\mc V}(\lambda)=\lambda^{-\frac14}\omega^{*\mc V}(1)\,.
\ee
Note that, as observed in the proof of Lemma \ref{lemma:bar_omega}, $\hat\omega=\omega^{*\mc V}(1)$.
Relation \eqref{eq:omegaV} is proved by a direct check, plugging it in \eqref{stat} and obtaining that
$$\begin{aligned}\nabla_\omega\mc L^{\mc V}(\lambda^{-\frac14}\hat\omega,\lambda)&=-2\lambda^{\frac34}[\hat\omega]^{-2}\Omega \hat\omega^{-1}+2\lambda[\alpha]^2\lambda^{-\frac14}\hat\omega\\
	&=\lambda^{\frac34}\l(-2[\hat\omega]^{-2}\Omega\hat\omega^{-1}+2 [\alpha]^2\hat\omega\r)\\
	&=\lambda^{\frac34}\nabla_\omega\mc L^{\mc V}(\hat\omega,1)=0\,.
\end{aligned}
$$
Eq. \eqref{eq:omegaV} and Proposition \ref{prop:Lagr}(v) imply that, for every $\beta$ such that $\mc A_\beta = \mc V$, $z^*(\beta)$ is proportional to $\hat\omega$, with the proportionality constant determined by the budget constraint $G^{\mc V}_\beta(z^*(\beta)) = 0$, which implies \eqref{eq:high}. Finally, note that $z^{\mc V}(\beta) \ge \1$ if and only if $\beta \ge \beta^0$, thus implying that $z^*(\beta) = z^{\mc V}(\beta)$ if and only if $\beta \ge \beta^0$. This concludes the proof of item (i).
\qed\end{proof}

\subsection{Proof of Theorem \ref{thm:volatility_robust}}\label{sec:monotonicity2}

This section provides the proof of Theorem \ref{thm:volatility_robust}.

\begin{proof}\emph{(of Theorem \ref{thm:volatility_robust}).}
	Existence and uniqueness of the optimal protection vector $z^*(\beta)$ follow from Lemma \ref{lemma:min-max}(i), from the strict convexity of $\bar\Phi_Q$ (Lemma \ref{lemma:Psi properties}(iii)) and from compactness and convexity of the domain $\mc Z_\beta$.
	
	By Lemma \ref{lemma:Psi properties}, $\bar\Phi_Q$ is strictly convex and satisfies
	\eqref{coercive}, \eqref{eq:derivata} with $c=2\min_{k,j}H_{kj}^2$, and \eqref{eq:limit},
	hence the results of Section \ref{sec:convex-general} apply.
	We now analyze the shape of the optimal solution $z^{\mc A}(\beta)$ for an arbitrary $\mc A \subseteq \mc V$ and prove its monotonicity in $\beta$, in order to apply Proposition \ref{prp:technical} and Corollary \ref{corol:final}.
	We let $\mc C = \mc C^{\mc A}$ and consider the split $H=(H_{\mc A}, H_{\mc C})$, where $H_{\mc A}$ and $H_{\mc C}$ are the submatrices consisting of the columns of $H$ with indices, respectively, in $\mc A$ and in $\mc C$. It follows from Proposition \ref{prop:Lagr}(iii)-(iv) that $z^{\mc A}(\beta) = (\omega^{*\mc A}(\lambda),\1_{\mc C})$ for the unique $\lambda = \gamma(\beta) > 0$ such that $G_\beta^{\mc A}(\omega^{*\mc A}(\lambda)) = 0$. From Proposition \ref{prop:Lagr}(i), $\omega^{*\mathcal A}(\lambda)$ is the unique stationary point of the Lagrangian function $\mc L^{\mc A}(\omega,\lambda)$ \eqref{eq:lagrangian} with $F = \bar\Phi_Q$.
	For convenience of notation, we set $\omega^*(\lambda)=\omega^{*\mathcal A}(\lambda)$ and omit the dependence on $\lambda$ when unnecessary.
	It follows from Lemma \ref{lemma:derPsi} that the stationary point $\omega^*(\lambda)$ of the Lagrangian $\mc L^{\mc A}(\omega,\lambda)$ satisfies
	\be [\omega^*(\lambda)]^{-3}(H_{\mc A}'\bar v(\omega^*(\lambda)))^2=\lambda[\alpha^{\mc A}]^2\omega^*(\lambda)\,,\ee
	where we let $\bar v (\omega) =  v(\omega,\1_{\mc C})$. 
	Equivalently,
	\be\label{stat-rob2} \omega^*(\lambda)=\lambda^{-\frac14}[\alpha^{\mc A}]^{-1/2}(H_{\mc A}'\bar v(\omega^* (\lambda)))^{\frac12}\,.\ee
	From Lemma \ref{lemma:Psi properties}(ii) and by letting $\bar\Phi_Q^{\mc A}(\omega^*) = \bar\Phi_Q((\omega^*,\1))$ we get that
	$$
	\left(\!\!\!\ba{cc}H_{\mc A} \!\!\! & H_{\mc C}\ea\!\!\!\right)
	\left(\!\!\!\ba{cc}[ \omega^*]^{-2} & \mathbf 0 \\ \mathbf 0 & \mathbf I \ea\!\!\!\right)
	\left(\!\!\!\ba{c}H'_{\mc A} \\ H'_{\mc C}\ea\!\!\!\right)\bar v(\omega^*) = \bar\Phi_Q^{\mc A}(\omega^*)\bar v(\omega^*)\,,
	$$
	or, equivalently,
	$$ \!(H_{\mc A}[\omega^*(\lambda) ]^{-2}H_{\mc A}'+H_{\mc C}H_{\mc C}')\bar v(\omega^*(\lambda))=\bar\Phi_{Q}^{\mc A}(\omega^*(\lambda) )\bar v(\omega^*(\lambda)).$$
	Plugging \eqref{stat-rob2} into this equation, we then get  
	\be\bar\Phi_{Q}^{\mc A}(\omega^*(\lambda))\bar  v(\omega^*(\lambda))-H_{\mc C}H_{\mc C}'\bar v(\omega^*(\lambda) ) = \lambda^{\frac12}H_{\mc A} \alpha^{\mc A}\,.\ee
	Since $H_{\mc A}[\omega^*(\lambda)]^{-2}H_{\mc A}'$ is entrywise positive (because $H$ is entrywise positive by Assumption \ref{ass:H} and $\mc A\neq\emptyset$) and $H_{\mc C}H_{\mc C}'$ is entrywise non-negative, by the Perron--Frobenius theorem
	$$
	\rho(H_{\mc C}H_{\mc C}')<\rho(H_{\mc A}[\omega^*(\lambda) ]^{-2}H_{\mc A}'+H_{\mc C}H_{\mc C}')= \bar\Phi_{Q}^{\mc A}(\omega^*(\lambda))\,,$$
	hence $\bar\Phi_{Q}^{\mc A}(\omega^*(\lambda))\mathbf I-H_{\mc C}H_{\mc C}'$ is invertible and 
	\be\label{eq:eigen}
	\bar v(\omega^*(\lambda))=\lambda^{\frac12}(\bar\Phi_{Q}^{\mc A}(\omega^*(\lambda))\mathbf I-H_{\mc C}H_{\mc C}')^{-1}H_{\mc A} \alpha^{\mc A}\,.
	\ee
	By letting 
	\be\label{eq:dom_mu}
	\tilde\mu(\lambda)=\bar\Phi_{Q}^{\mc A}(\omega^*(\lambda))>\rho(H_{\mc C}H_{\mc C}')\,, \quad \forall \lambda > 0\,,
	\ee
	and plugging \eqref{eq:eigen} into \eqref{stat-rob2}, we obtain that the optimum has the form
	\be\label{eq:tilde_omega_pr} \omega^*(\lambda)=[\alpha^{\mc A}]^{-\frac12}(H_{\mc A}'(\tilde\mu(\lambda)\mathbf I-H_{\mc C}H_{\mc C}')^{-1}H_{\mc A} \alpha^{\mc A})^{\frac12}\,,\ee
	where the inverse matrix exists for every $\lambda>0$ because of \eqref{eq:dom_mu}.
	We now impose that $G^{\mc A}_\beta(\omega^*(\lambda)) = 0$, that is,
	$$
	\begin{aligned}
		\gamma^{-1}(\lambda) &= \beta 
		= \beta_{\min}^{\mc C} + \1'[\alpha^{\mc A}]^2 \omega^*(\lambda)^2 \\ 
		&= \beta_{\min}^{\mc C} + (\alpha^{\mc A})'H_{\mc A}'(\tilde\mu(\lambda)\mathbf I-H_{\mc C}H_{\mc C}')^{-1}H_{\mc A} \alpha^{\mc A}\,,
	\end{aligned}
	$$
	where the first equivalence follows from Proposition \ref{prop:Lagr}(iii).
	Since both the protection vector $\omega^*(\lambda)$ and the budget $\gamma^{-1}(\lambda)$ depend on $\lambda$ via $\tilde\mu(\lambda)$, we parametrize them in a new variable $\mu$. To this end, we define
	for every $\mu > \rho(H_{\mc C}H_{\mc C}')$
	$$
	\bar\zeta(\mu) = \beta_{\min}^{\mc C} + (\alpha^{\mc A})'H_{\mc A}'(\mu\mathbf I-H_{\mc C}H_{\mc C}')^{-1}H_{\mc A} \alpha^{\mc A},
	$$
	$$
	\bar\omega^{*\mc A}(\mu) = [\alpha^{\mc A}]^{-\frac12}(H_{\mc A}'(\mu \mathbf I-H_{\mc C}H_{\mc C}')^{-1}H_{\mc A} \alpha^{\mc A})^{\frac12}\,.
	$$
	Note that both functions are strictly decreasing, since
	\be\label{eq:inv_zeta}
	\!\!(\mu\mathbf I-H_{\mc C}H_{\mc C}')^{-1} = \! \frac{1}{\mu}\left(\mb I - \frac{H_{\mc C}H_{\mc C}'}{\mu}\right)^{-1} \!\!\!\! = \sum_{j=0}^{+\infty} \frac{(H_{\mc C}H_{\mc C}')^j}{\mu^{j+1}}
	\ee
	and since $H$ is entrywise positive by Assumption \ref{ass:H}. Thus, in particular $\bar\zeta$ is also invertible.
	Hence, using Proposition \ref{prop:Lagr} we get that, for budget $\beta > \beta_{\min}^{\mc C}$, the optimum has the form $z^{\mc A}(\beta) = (\bar\omega^{*\mc A}(\bar\zeta^{-1}(\beta)),\1_{\mc C})$. Moreover, if $\mc A = \mc A_\beta$ is the optimal set of active nodes, then $z^*(\beta) = z^{\mc A}(\beta)$ by Proposition \ref{prop:Lagr}(v). This proves item (iv).
	
	We now prove the monotonicity of $z^{\mc A}(\beta)$ for every $\mc A \subseteq \mc V$. This follows from the fact that $\bar\omega^{*\mc A}(\bar\zeta^{-1}(\beta))$ is the composition of decreasing functions and is therefore increasing. 
	Thus,
	$z^{\mc A}(\beta) = (\bar\omega^{*\mc A}(\bar\zeta^{-1}(\beta)),\1_{\mc C})$
	is non-decreasing, hence Proposition \ref{prp:technical} and Corollary \ref{corol:final} apply. 
	
	The continuity and monotonicity of the solution (item (ii) of the theorem) are proved by the monotonicity of $z^{\mc A}(\beta)$ and Proposition \ref{prp:technical}. Item (iii) of the theorem is proved by Corollary \ref{corol:final}. 
	
	We are left with proving item (i). Proposition \ref{prop:Lagr}(iii)-(iv)-(v) implies that, for every $\beta$ such that $\mc A_\beta = \mc V$,
	\be\label{eq:full_support1}
	z^*(\beta) = z^{\mc V}(\beta) = \omega^{*\mc V}(\lambda)\,,
	\ee for the unique $\lambda = \gamma(\beta) > 0$ such that $G_\beta^{\mc V}(\omega^{*\mc V}(\lambda))=0$. We now aim to find $\omega^{*\mc V}(\lambda)$ and the set of $\beta$ such that $\mc A_\beta = \mc V$. To this end, we use Proposition \ref{prop:Lagr}(i) and find the unique stationary point of the Lagrangian function $\mc L^{\mc V}(\omega,\lambda)$ defined in \eqref{eq:lagrangian} with $F = \bar\Phi_Q$. It follows from Lemma \ref{lemma:derPsi} that the stationary point $\omega^{*\mc V}$ of the Lagrangian $\mc L^{\mc V}(\omega,\lambda)$ can be rewritten as
	$$ [\omega^{*\mc V}(\lambda)]^{-3}(H' v(\omega^{*\mc V}(\lambda)))^2=\lambda[\alpha]^2\omega^{*\mc V}(\lambda)\,.$$
	Hence,
	\be\label{stat-rob} \omega^{*\mc V}(\lambda)=\lambda^{-\frac14}[\alpha]^{-1/2}(H' v(\omega^{*\mc V}(\lambda)))^{\frac12}\,.\ee
	Substituting it in the eigenvector equality (see Lemma \ref{lemma:Psi properties}(ii))
	$$ H[\omega^{*\mc V}(\lambda) ]^{-2}H'v(\omega^{*\mc V}(\lambda))=\bar\Phi_{Q}(\omega^{*\mc V}(\lambda)) v(\omega^{*\mc V}(\lambda))\,,$$
	we obtain 
	$$\begin{aligned}\bar\Phi_{Q}(\omega^{*\mc V})v(\omega^{*\mc V})&=\lambda^{\frac12}H [\alpha][H'v(\omega^{*\mc V})]^{-1}H'v(\omega^{*\mc V})\\ &=\lambda^{\frac12}H\alpha\,.\end{aligned}$$
	Since the two-norm of $v(\omega^{*\mc V}(\lambda))$ is by definition equal to one (cf. Lemma \ref{lemma:derPsi}), this yields $v(\omega^{*\mc V}(\lambda))=H\alpha/||H\alpha||_2$. Therefore, it follows from \eqref{stat-rob} that the unique stationary point of the Lagrangian is
	\be\label{eq:lemma5} \omega^{*\mc V}(\lambda)=\lambda^{-\frac14}\|H\alpha\|_2^{-\frac12}[\alpha]^{-\frac12}(H'H\alpha)^{\frac12}\,.\ee
	Imposing that $G^{\mc V}_\beta(\omega^{*\mc V}(\lambda)) = 0$, we obtain
	$$
	\beta = \1'[\alpha]^2 (\omega^{*\mc V}(\lambda))^2 = \lambda^{-\frac 12}\|H\alpha\|_2^{-1} \alpha' H'H\alpha\,,
	$$
	hence 
	$
	\lambda^{-\frac 14} = \beta^{\frac 12} \|H\alpha\|_2^{\frac 12}(\alpha'H'H\alpha)^{-\frac 12}$. 
	Plugging this expression into \eqref{eq:lemma5} and using \eqref{eq:full_support1}, we finally get
	$$ \begin{aligned} z^{\mc V}(\beta)  = \omega^{*\mc V}(\lambda) & =  \beta^{\frac12}(\alpha'H'H\alpha)^{-\frac12}([\alpha]^{-1}H'H\alpha)^{\frac12} \\
		& = \frac{\bar\omega}{\|[\alpha]\bar\omega\|_2} \sqrt\beta\,,
	\end{aligned}$$
	where the last equality follows from the fact that $$\alpha'H'H\alpha = \1'[\alpha]^2[\alpha]^{-1}H'H\alpha = \1'[\alpha]^2 \bar\omega^2 = \|[\alpha]\bar\omega\|^2_2\,.$$
	Finally, note that $z^\mc V(\beta) \ge \1$ if and only if $\beta \ge \beta^0$, thus implying that $z^*(\beta) = z^{\mc V}(\beta)$ if and only if $\beta \ge \beta^0$. This concludes the proof.
	\qed\end{proof}

\section{Conclusion}\label{sec:conclusion}
We have studied the design of optimal interventions for volatility reduction in linear network equilibrium models subject to correlated shocks, both when the shock covariance matrix is known and when it is chosen by an adversary that observes the intervention. We have shown that correlations substantially change the problem: interventions designed for idiosyncratic shocks may perform very poorly and the optimal interventions lose the water-filling structure found in \cite{PartI}. Nonetheless, some key features survive: the optimal intervention is unique, continuous and monotone in the budget, its support changes at finitely many budget levels, and, for large budgets, it is proportional to a suitable centrality measure. Moreover, the whole curve of optimal interventions can be computed exactly in the robust problem and numerically in the non-robust one. Both results rely on a general analysis of a class of convex problems whose solutions are monotone in the budget, which may prove useful in other intervention problems.

Several questions remain open. First, the non-robust analysis relies on the non-negativity of the matrix $K\circ M'QM$, which rules out some relevant applications, such as games with strategic substitutes and opinion dynamics with antagonistic interactions; whether monotonicity in the budget persists without this assumption is an interesting question. Second, the robust problem considered here gives full freedom to the adversary; intermediate settings, in which the planner has partial information on the covariance structure, would bridge the two problems studied in this paper. In our model, the budget of the adversary only constrains the variances of the shocks, so that correlations come at no cost; penalizing correlations as well would lead to a different, and possibly more realistic, adversarial model. Finally, extending the analysis to dynamic models, where shocks propagate over time rather than through a static equilibrium, is a natural direction for future research.

\bibliographystyle{IEEEtran}
\bibliography{references}

\appendix
\label{app}
We start by establishing a technical result.

\begin{lemma}\label{lemma:PD}
	Consider two symmetric matrices $S, T$ in $\R^{n \times n}$ and their Hadamard product $P$ in $\R^{n \times n}$, with entries $P_{ij} = S_{ij} T_{ij}$ for every $i,j = 1,\dots,n$. If one of $S$ and $T$ is positive definite and the other is positive semidefinite with positive diagonal entries, then $P$ is positive definite.
\end{lemma}
\begin{proof}
	We prove the statement under the assumption that $T$ is positive definite and $S$ is positive semidefinite with positive diagonal. The opposite case follows from the commutativity of the Hadamard product.
	Given a vector $a \neq \mb 0$ in $\R^n$, we have
	\be\label{eq:proofOmega}
	\ba{rcl}
	a'P a & = & \trace(S[a]T[a]) \\[3pt] 
	& = &\trace(S[a]T^{1/2}T^{1/2}[a]) \\[3pt] 
	& = & \trace(T^{1/2}[a]S[a]T^{1/2})\,,
	\ea
	\ee
	where the first identity follows from $$a'(S \circ T)a = \sum_{i,j} a_i S_{ij} T_{ji} a_j = \trace([a]S[a]T)\,,$$ $T^{1/2}$ is the unique symmetric positive definite matrix such that $T = T^{1/2} T^{1/2}$, and the last equivalence follows from the cyclic property of the trace of product of matrices. Now, note that $T^{1/2}[a]S[a]T^{1/2}$ is positive semidefinite, hence its trace is non-negative, and in particular equals $0$ if and only if $T^{1/2}[a]S[a]T^{1/2} = \mb 0$.
	Since 
	$T^{1/2}$ is invertible, it follows that
	$T^{1/2}[a]S[a]T^{1/2} = \mb 0$ if and only if $[a]S[a] = \mb 0$. However, since $S$ has positive diagonal elements and $a \neq \mb 0$, there exists at least one index $i$ such that $([a]S[a])_{ii} = a_{i}^2 S_{ii} > 0$. This yields $a'Pa > 0$ for every vector $a \neq \mb 0$ and therefore proves the fact that $P$ is positive definite. \qed
\end{proof}

In fact, requiring that  one of $S$ and $T$ is symmetric is sufficient for the statement, but we shall apply the result to the case of two symmetric matrices.
We can now prove Proposition \ref{prop:Omega1}.

\begin{proof}{\emph{(of Proposition \ref{prop:Omega1})}}
The fact that $\Omega$ is entrywise non-negative follows from (i) and from the fact that $A$ is non-negative and irreducible, which ensures that all elements of $M$ are positive.
It remains to prove that $\Omega$ is positive definite. Notice that $K$ and $W = M'QM$
are symmetric, and that $W$ is positive semidefinite since $Q$ is so.

(a) Since $Q\ne0$ is entrywise non-negative and $M$ is entrywise positive, $W_{ii}=\sum_{j,k}M_{ji}Q_{jk}M_{ki}>0$ for every $i=1,\dots,n$.
Hence, $W$ is positive semidefinite with positive diagonal entries, and $K$ is positive
definite, so that $\Omega=K\circ W$ is positive definite by Lemma~\ref{lemma:PD}.

(b) Since $M$ is invertible and $Q$ is positive definite, for
every $x\ne0$ we have $x'Wx=(Mx)'Q(Mx)>0$, i.e., $W$ is positive definite. Since $K$ is
positive semidefinite with positive diagonal entries, $\Omega$ is positive definite by
Lemma~\ref{lemma:PD}. \qed
\end{proof}

\begin{IEEEbiography}[{\includegraphics[width=1in,height=1.25in,clip,keepaspectratio]{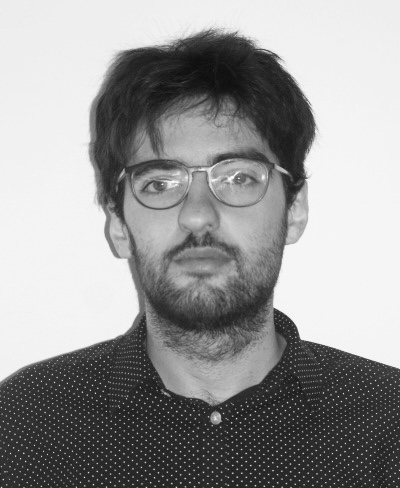}}]{Leonardo Cianfanelli} received the B.Sc.  in Physics and Astrophysics in 2014 from Universit\`a  di Firenze, Italy, the M.S. in Physics of Complex Systems in 2017 from Universit\`a  di Torino, Italy, and the PhD in Pure and Applied Mathematics in 2022 from Politecnico di Torino, Italy. He is currently a Research Assistant at the Department of  Mathematical Sciences, Politecnico di Torino, Italy. He was a Visiting Student at the Laboratory for Information and Decision Systems, Massachusetts Institute of Technology, in 2018--2020. His research focuses on control in network systems, with application to epidemics, transportation, and social and productive networks.
\end{IEEEbiography}

\begin{IEEEbiography}[{\includegraphics[width=1in,height=1.25in,clip,keepaspectratio]{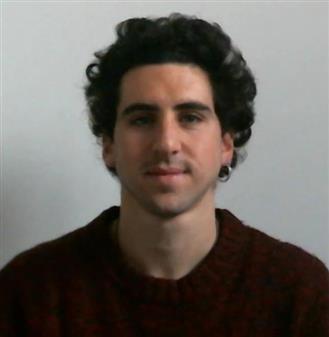}}]
		{Luca Damonte} received the M.Sc.\ degree in Mathematical Engineering in 2018 and the Ph.D.\ degree in Pure and Applied Mathematics in 2023, both from Politecnico di Torino, Italy. He was then a Post-Doctoral Fellow at the Department of Economics and Finance of Luiss University, Rome, Italy. He is currently a high school teacher at Liceo Scientifico ``Michelangelo'', Cagliari, Italy. His research interests lie at the interface between network systems, optimization, and game theory, with a focus on targeted intervention problems in socio-economic networks.
\end{IEEEbiography}

\begin{IEEEbiography}[{\includegraphics[width=1in,height=1.25in,clip,keepaspectratio]{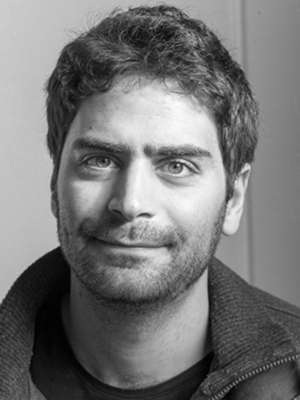}}]
{Giacomo Como}(M'12) is  a  Professor at  the Department  of  Mathematical  Sciences,  Politecnico di  Torino,  Italy. He is also a Senior Lecturer  at  the  Automatic  Control  Department, Lund  University,  Sweden.  He  received the B.Sc., M.S., and Ph.D.~degrees in Applied Mathematics  from  Politecnico  di  Torino, Italy, in  2002,  2004, and 2008, respectively. He was a Visiting Assistant in  Research  at  Yale  University  in  2006--2007  and  a Postdoctoral  Associate  at  the  Laboratory  for  Information  and  Decision  Systems,  Massachusetts  Institute of Technology in  2008--2011. Prof.~Como currently serves as Senior Editor for the \textit{IEEE Transactions on Control of Network Systems}, as Associate  Editor  for \textit{Automatica}, and as the  chair  of the  {IEEE-CSS  Technical  Committee  on  Networks  and  Communications}. He served as Associate Editor for the  \textit{IEEE Transactions on Network Science and Engineering} (2015-2021) and for the \textit{IEEE Transactions on Control of Network Systems} (2016-2022).  He was  the  IPC  chair  of  the  IFAC  Workshop  NecSys'15  and  a  semiplenary speaker  at  the  International  Symposium  MTNS'16.  
He  is  recipient  of  the 2015  George S. ~Axelby  Outstanding Paper Award.  His  research interests  are in  dynamics,  information,  and  control  in  network  systems, with  applications to  infrastructure,  social,  and  economic networks.
\end{IEEEbiography}

\begin{IEEEbiography}[{\includegraphics[width=1in,height=1.25in,clip,keepaspectratio]{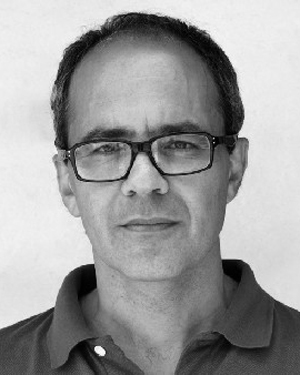}}]
{Fabio Fagnani}
received the Laurea degree in Mathematics from the University of Pisa and the Scuola Normale Superiore, Pisa, Italy, in 1986. He received the PhD degree in Mathematics from the University of Groningen,  Groningen,  The  Netherlands,  in 1991. From 1991 to 1998, he was an Assistant Professor at the Scuola Normale Superiore. In 1997, he was a Visiting Professor at the Massachusetts Institute of Technology. Since 1998, he has been with the Politecnico of Torino. From 2006 to 2012, he acted as Coordinator of the PhD program in Mathematics for Engineering Sciences at Politecnico di Torino. From 2012 to 2019, he served as the Head of the Department of Mathematical Sciences, Politecnico di Torino. His current research focuses on network systems, inferential distributed algorithms, and opinion dynamics. He is an Associate Editor of the \textit{IEEE Transactions on Automatic Control} and served in the same role for the \textit{IEEE Transactions on Network Science and Engineering} and the \textit{IEEE Transactions on Control of Network Systems}.
\end{IEEEbiography}

\end{document}